%% file: ieee_pimrc_main.tex
\pdfoutput=1
\documentclass[jounral]{IEEEtran}
\usepackage[printonlyused]{acronym}

\usepackage{amsmath,amssymb,amsfonts}
\usepackage{algorithmic}
\usepackage{graphicx}
\usepackage{array}
\usepackage{multirow}
\usepackage{booktabs}
\usepackage{textcomp}
\usepackage{xcolor}
\usepackage{mathtools}
\usepackage{placeins}
\usepackage{afterpage}
\usepackage{hyperref}
\hypersetup{hidelinks}
\usepackage{subfig}
\usepackage{multicol}
\usepackage{bm}
\usepackage{enumitem}
\usepackage{makecell}
\usepackage{longtable}
\usepackage{array}
\usepackage{colortbl}
\usepackage[size=small]{caption}
\usepackage{etoolbox}
\makeatletter
\patchcmd{\@makecaption}
  {\scshape}
  {}
  {}
  {}
\makeatletter
\patchcmd{\@makecaption}
  {\\}
  {.\ }
  {}
  {}
\makeatother
\def\tablename{TABLE}

{}

\makeatletter
\renewcommand{\fnum@figure}{Figure \thefigure}
\makeatother

\begin{document}

\title{Radiofrequency Sensing in Biological Tissue: Experimental Characterization and Implications for In-Body Localization}
\author{Filip Lemic, Marco Rossanese, Gerard Calvo Bartra, Anna Bernadas Call, Jordi Romeu, Xavier Costa-P\'erez
\vspace{-3mm}
\thanks{\copyright\ 2026 IEEE. Personal use of this material is permitted. Permission from IEEE must be obtained for all other uses, in any current or future media, including reprinting/republishing this material for advertising or promotional purposes, creating new collective works, for resale or redistribution to servers or lists, or reuse of any copyrighted component of this work in other works. This is the authors' accepted version of an article accepted for publication in IEEE Transactions on NanoBioscience, DOI \href{https://doi.org/10.1109/TNB.2026.3761792}{10.1109/TNB.2026.3761792}.}
\thanks{
Contact person: Filip Lemic (email: \url{filip.lemic@i2cat.net})}
\thanks{
Filip Lemic, Gerard Calvo Bartra, Anna Bernadas Call, and Xavier Costa-P\'erez are with the AI-driven Systems Lab, i2CAT Foundation, Spain.}
\thanks{
Marco Rossanese is with NEC Laboratories Europe GmbH, Germany.}
\thanks{
Jordi Romeu is with the Department of Signal and Communications, Universitat Politècnica de Catalunya, 08034 Barcelona, Spain.}
\thanks{F. Lemic is also with the Faculty of Electrical Engineering and Computing, University of Zagreb, Croatia.}%

\thanks{
Xavier Costa-P\'erez is also with NEC Laboratories Europe GmbH, Germany, and ICREA, Spain.}
}

\maketitle

\begin{abstract}
In-body sensing using radiofrequency (RF) signals has emerged as a promising approach for enabling minimally invasive diagnostics and continuous monitoring in gastrointestinal applications. However, the reliability of RF-based localization and sensing is constrained by complex propagation effects in biological tissues, including strong attenuation, frequency-dependent absorption, and phase instability. In this paper, we present a controlled experimental framework for systematically characterizing RF signal behavior in biologically relevant environments. Using backscatter-based measurements across multiple materials, frequencies, and spatial configurations, we analyze signal quality, phase consistency, and localization performance under representative conditions. Our results reveal limitations arising from signal degradation and intrinsic phase ambiguity, which persist even under controlled settings and significantly constrain achievable localization accuracy. Building on these findings, we derive system-level insights and design guidelines for RF-based in-body sensing systems, highlighting trade-offs between signal quality, algorithmic complexity, and practical deployability. These results provide a deeper understanding of the feasibility and limitations of RF-based in-body sensing and establish a foundation for the development of robust and scalable biomedical sensing technologies.

\end{abstract}

\input{acronym_def}
\input{introduction}
\input{use_cases}

\input{related_works}
\input{methodology}
\input{remix}
\input{results}
\input{discussion}

\input{conclusion}

\vspace{-1mm}
\section*{Acknowledgment}
This work was partially funded by the EU's Horizon Europe program
under Grant No 101139130 (6G-DISAC), and Ministerio de Ciencia e Innovación (MICINN) and the Fondo Social Europeo Plus (FSE+) under Grants No PID2022-136869NB-C31 and PID2025-172120NB-C32 / AEI / 10.13039/501100011033 / FEDER.

\vspace{-1mm}
\bibliographystyle{ieeetr}  
\bibliography{biblio}

\section*{Biographies}
\vspace{-35pt}

\begin{IEEEbiography}[{\includegraphics[width=1in,height=1.25in,clip,keepaspectratio]{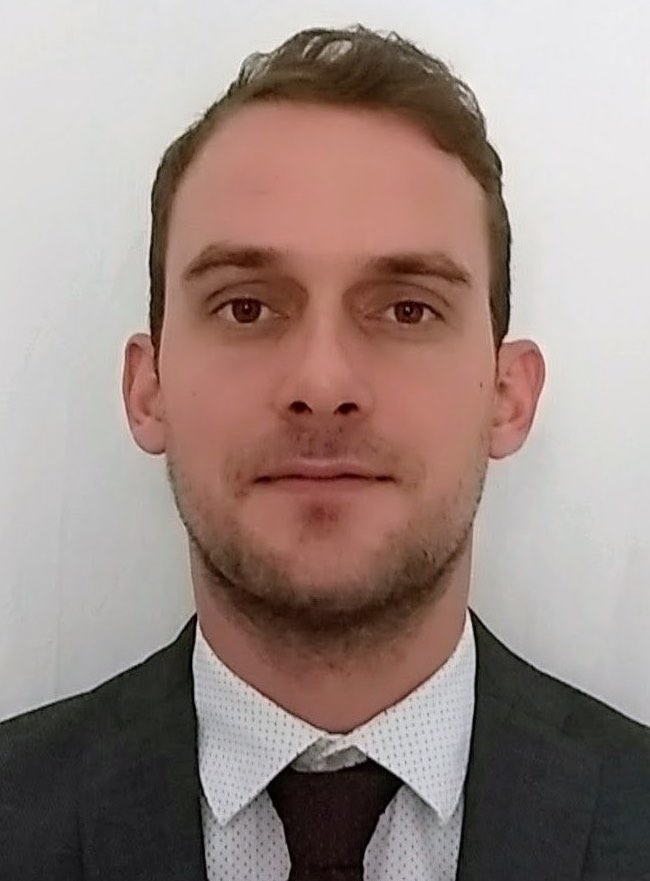}}]{Filip Lemic} is a senior researcher and research lead at the i2Cat Foundation and a visiting researcher at the University of Zagreb. He held positions at the University of Antwerp, imec, Universitat Politècnica de Catalunya, University of California at Berkeley, Shanghai Jiao Tong University, FIWARE Foundation, and Technische Universität Berlin. He received his M.Sc. and Ph.D. from the University of Zagreb and Technische Universität Berlin, respectively. 
\vspace{-5pt}
\end{IEEEbiography}

\begin{IEEEbiography}[{\includegraphics[width=1in,height=1.25in,clip,keepaspectratio]{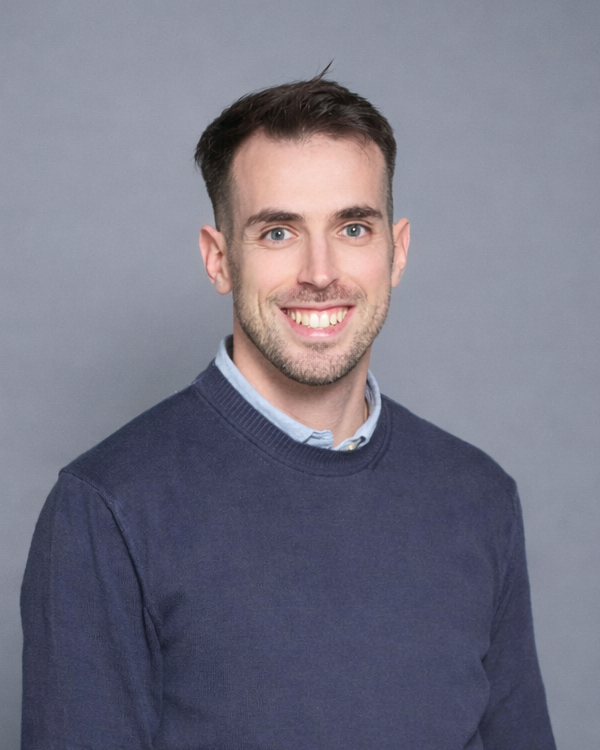}}]{Marco Rossanese} received the B.Sc. degree in information engineering and the M.Sc. degree in ICT for Internet and multimedia from the University of Padova, Padua, Italy, in 2017 and 2019, respectively, and the Ph.D. degree in computer science from the Technical University of Darmstadt, Darmstadt, Germany, in 2024. He is currently a Senior Scientist with NEC Laboratories Europe GmbH. In 2019, he was an intern with ABB Corporate Research, Sweden, and in 2022, a Visiting Researcher with Telefónica, Spain. He has actively contributed to European Union research initiatives, including the SNS JU 6G-DISAC, SNS JU RISE-6G, and ETN MINTS projects. His current research interests include non-terrestrial networks (NTN), satellite communications, integrated sensing and communications (ISAC), reconfigurable intelligent surfaces (RIS), and embedded wireless system design.
\end{IEEEbiography}
\vspace{-5pt}

\begin{IEEEbiography}[{\includegraphics[width=1in,height=1.25in,clip,keepaspectratio]{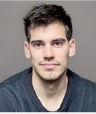}}]{Gerard Calvo Bartra} is a Research Engineer at i2Cat, specializing in the development of advanced localization systems. He received his B.Sc. in Data Science and Engineering from the Universitat Politècnica de Catalunya in 2023, and is currently pursuing an MSc in Advanced Mathematics at UPC. His primary research interests lie in applied artificial intelligence within the medical field, specifically focusing on AI-based flow-guided localization solutions.
\vspace{-5pt}
\end{IEEEbiography}

\begin{IEEEbiography}[{\includegraphics[width=1in,height=1.25in,clip,keepaspectratio]{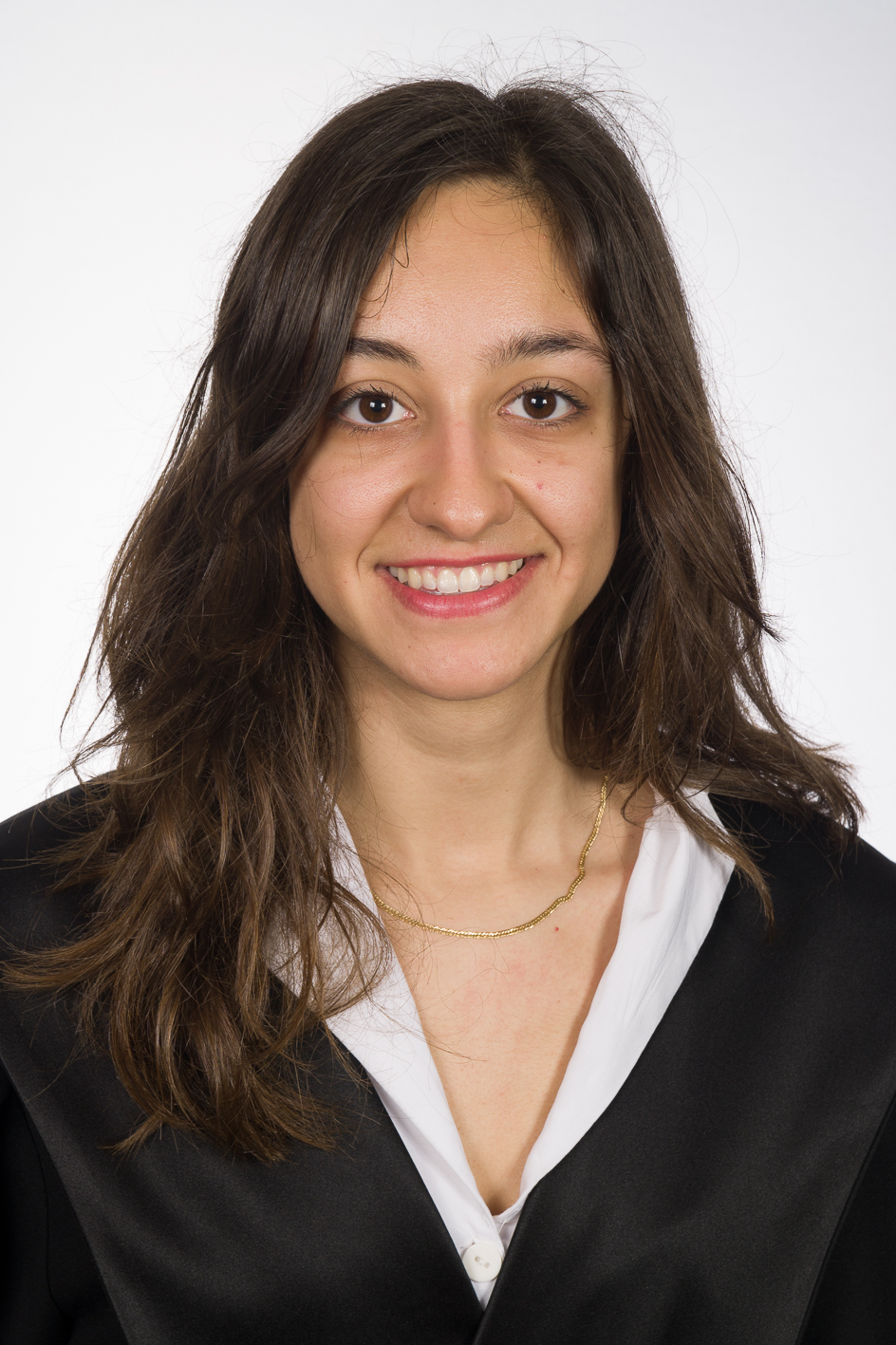}}]{Anna Bernadas Call} received her Bachelor's degrees in Mathematics and Computer Science from the Universitat Politècnica de Catalunya (UPC), Spain. She is currently pursuing a Master's degree in Biomedical Engineering at Aalto University, Finland. Her research experience includes work at the i2CAT Foundation in Barcelona, the Princess Margaret Cancer Centre in Toronto, and the Barcelona Supercomputing Center, spanning medical device localization, machine learning and computational biology.
\vspace{-5pt}
\end{IEEEbiography}

\begin{IEEEbiography}[{\includegraphics[width=1in,height=1.25in,clip,keepaspectratio]{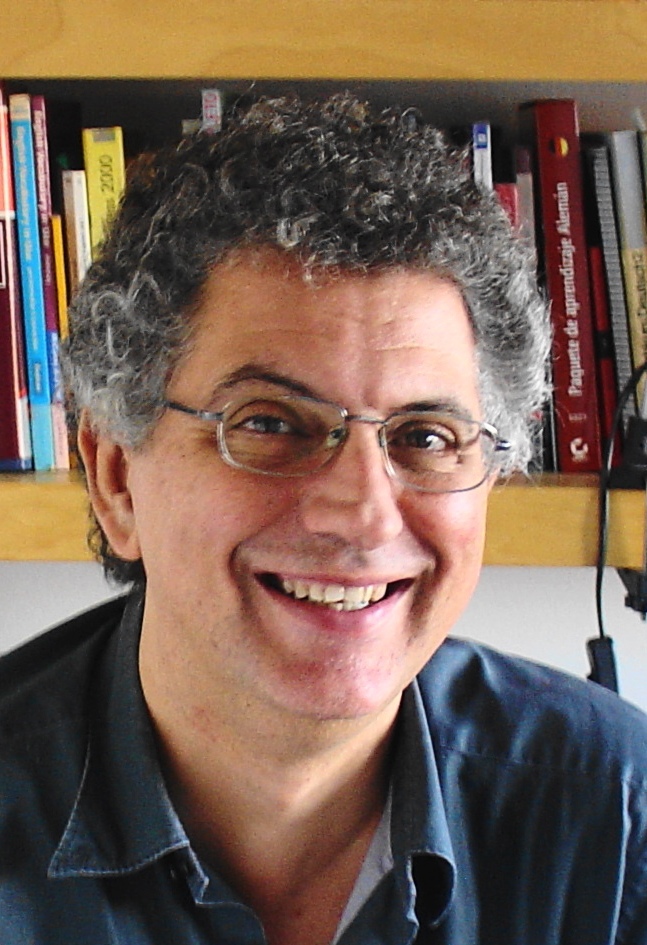}}]{Jordi Romeu} received the Ingeniero de Telecomunicación and Doctor Ingeniero de Telecomunicación, both from the Universitat Politècnica de Catalunya (UPC) in 1986 and 1991, respectively. In 1985, he joined the Antennalab at the Signal Theory and Communications Department, at UPC. Currently, he is a Full Professor there, where he is engaged in research in antenna near-field measurements, antenna diagnostics, and antenna design. He was visiting scholar at the Antenna Laboratory, University of California, Los Angeles, in 1999, on a NATO Scientific Program Scholarship, and in 2004 at the University of California Irvine. Dr. Romeu was Grand Winner of the European IT Prize, awarded by the European Commission, for his contributions to the development of fractal antennas in 1998. He is IEEE Fellow.
\vspace{-5pt}
\end{IEEEbiography}

\begin{IEEEbiography}[{\includegraphics[width=1in,height=1.25in,clip,keepaspectratio]{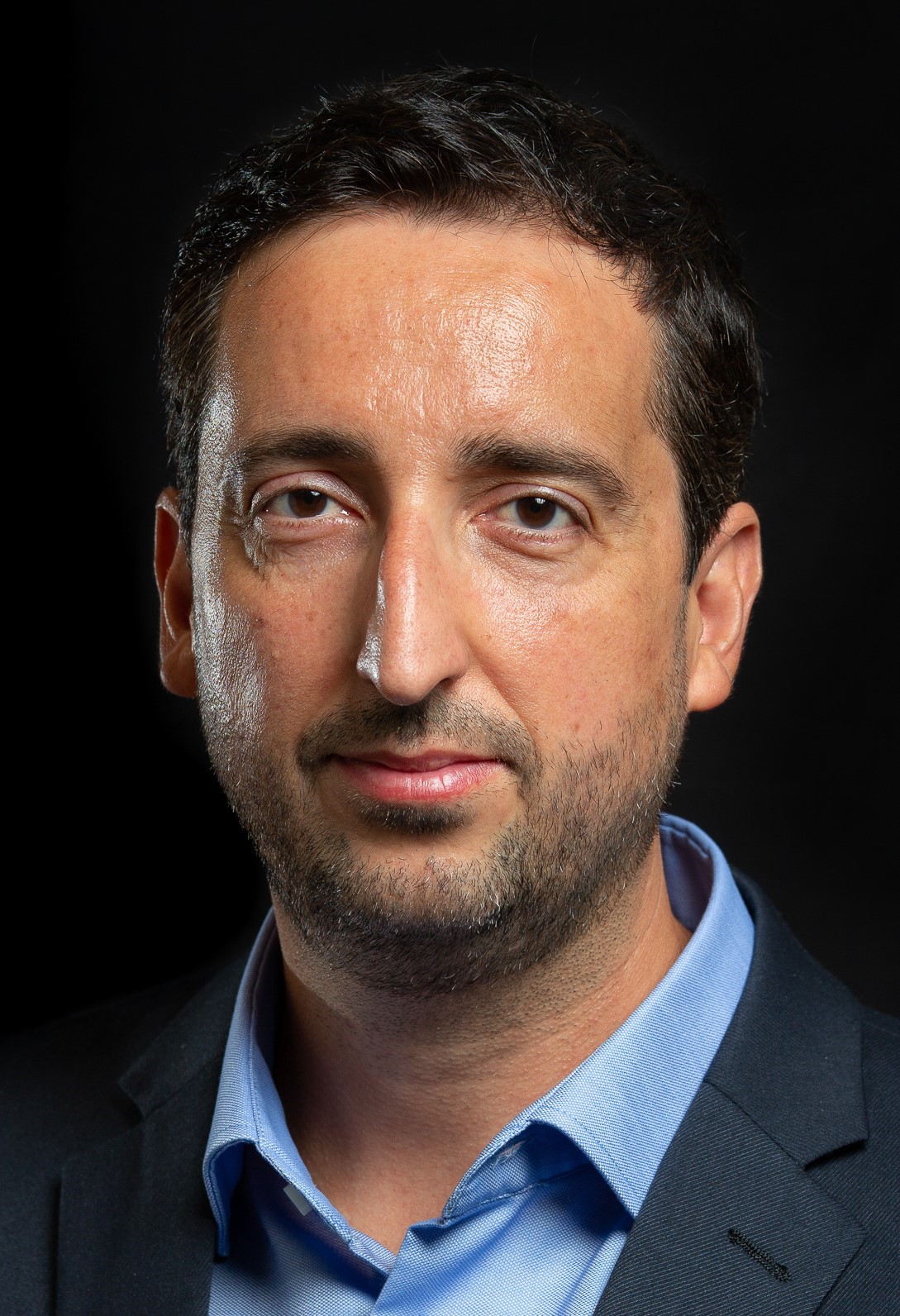}}]{Xavier Costa Pérez} is an ICREA Research Professor and Scientific Director at the i2cat Research Center, concurrently leading 5G/6G R\&D at NEC Laboratories Europe. His team consistently delivers impactful research, evidenced by publications in top-tier scientific venues and numerous awards for successful technology transfers. Notably, his innovations have been integrated into commercial mobile phones, base stations, and network management systems, and have spurred the creation of multiple start-ups. He has also served on organizing committees for prominent conferences (e.g., ACM MOBICOM, IEEE INFOCOM) and as an Editor for leading journals like IEEE Transactions on Mobile Computing (TMC), IEEE Transactions on Communications (TCOM), as well as Elsevier Computer Communications (COMCOM). Dr. Costa-Pérez holds M.Sc. and Ph.D. degrees in Telecommunications from the Polytechnic University of Catalonia (UPC), receiving a national award for his doctoral thesis. He is the inventor of approximately 100 granted patents.
\vspace{-5pt}
\end{IEEEbiography}

\end{document}

%% file: acronym_def.tex

\acrodef{GI}{Gastrointestinal}
\acrodef{RF}{Radio Frequency}
\acrodef{SNR}{Signal-to-Noise Ratio}
\acrodef{NLOS}{Non-Line-of-Sight}
\acrodef{GPS}{Global Positioning System}
\acrodef{PSD}{Power Spectral Density}
\acrodef{SISO}{Single-Input Single-Output}
\acrodef{MIMO}{Multi-Input Multi-Output}
\acrodef{USRP}{Universal Software Radio Peripheral}
\acrodef{ML}{Machine Learning}
\acrodef{RSS}{Received Signal Strength}
\acrodef{ToA}{Time of Arrival}
\acrodef{RFID}{Radio-Frequency Identification}

%% file: introduction.tex
\vspace{-1mm}
\section{Introduction}

The prevalence of gastrointestinal (GI) diseases represents a major global health challenge, affecting millions of individuals annually and placing substantial burden on healthcare systems~\cite{wang2023global}. Accurate diagnosis of these conditions requires not only detecting abnormalities but also determining their precise anatomical locations, as disease manifestation and progression are strongly region-dependent. In this context, ingestible capsule technologies have emerged as a promising paradigm for minimally invasive diagnostics, enabling full traversal of the GI tract while acquiring visual, biochemical, and physiological data~\cite{cao2024robotic}. However, despite their growing capabilities, their clinical utility remains constrained by the lack of reliable localization. Without spatial awareness, sensed information cannot be consistently associated with anatomical regions, limiting its interpretability and diagnostic value.

Radiofrequency (RF) sensing offers a compelling pathway toward enabling localization and communication for in-body devices. Unlike imaging-based techniques, RF systems can operate continuously and non-invasively, and are compatible with low-power or passive devices. However, RF propagation in biological tissue is subject to severe attenuation, frequency-dependent absorption, and complex multipath effects driven by heterogeneous dielectric properties~\cite{gabriel1996dielectric, andreuccetti1997internet, itis_database}. These effects limit the reliability of RF-based sensing and localization, particularly in realistic in-body environments where signal degradation and variability are unavoidable. While prior work has explored RF-based localization and communication for capsule endoscopy~\cite{than2012review, bianchi2019localization, vasisht2018body}, including recent AI-assisted wearable arrays for active capsules~\cite{hasnain2026ai}, soft microrobotic wireless sensors~\cite{gao2025soft}, and penetrative microwave sensing~\cite{song2026ossi}, a systematic understanding of how RF signals behave in biologically relevant conditions, as well as how this behavior constrains sensing and localization performance under severe attenuation and multipath, remains incomplete.

In this paper, we address this gap by presenting a controlled experimental framework for RF-based in-body sensing. Using backscatter-based measurements across multiple materials, frequencies, and spatial configurations, we provide a detailed characterization of RF signal behavior in biologically relevant environments. Rather than focusing solely on localization accuracy, we use localization as a probing mechanism to systematically analyze the underlying sensing capabilities of RF systems in biological media, enabling the identification of limitations arising from signal attenuation, phase instability, and intrinsic ambiguity. Building on this analysis, we further derive system-level insights and design guidelines for the development of robust RF in-body sensing systems.

Specifically, the primary contributions are as follows:
\begin{itemize}
\item \textbf{Systematic experimental framework:} We establish a controlled testbed to evaluate passive RF backscatter propagation through chicken and pork surrogates, benchmarked against a free-space reference, with two-dimensional scans along the lateral and depth axes. Unlike recent state-of-the-art active transmitting capsules, our framework isolates the physical propagation limits of battery-free backscatter.
\item \textbf{Algorithmic limitations:} We evaluate two representative physics-based multi-frequency estimators and a cross-validated ensemble of frequency pairs. Multi-frequency aggregation reduces depth-axis phase ambiguity in free space, and the held-out ensemble also reduces it in chicken (intermediate attenuation), although the ensemble requires labeled calibration positions in the same tissue. In pork (extreme attenuation) and along the lateral axis, we find no statistically significant benefit, which suggests that, under these conditions, the achievable gains are limited by attenuation and boundary reflections.
\item \textbf{Statistical characterization:} We provide a statistical evaluation of lateral and depth localization errors, identifying where multi-frequency estimation helps and where tissue attenuation and boundary reflections limit it.
\item \textbf{Design guidelines:} We summarize the empirical propagation limits as engineering trade-offs and design guidelines for future passive in-body sensing platforms.
\end{itemize}

This paper is structured as follows. Section~II presents clinical use cases and system requirements for in-body localization and sensing. Section~III provides an overview of related efforts. Section~IV describes the experimental framework and evaluation methodology. Section~V introduces the representative localization approaches. Section~VI presents experimental insights into signal behavior and localization performance. Section~VII outlines design guidelines for RF-based in-body localization, and Section~VIII concludes the paper.

%% file: use_cases.tex
\section{Use Cases and Requirements for In-body Localization}

\begin{figure}[t]
\centerline{\includegraphics[width=0.9\columnwidth]{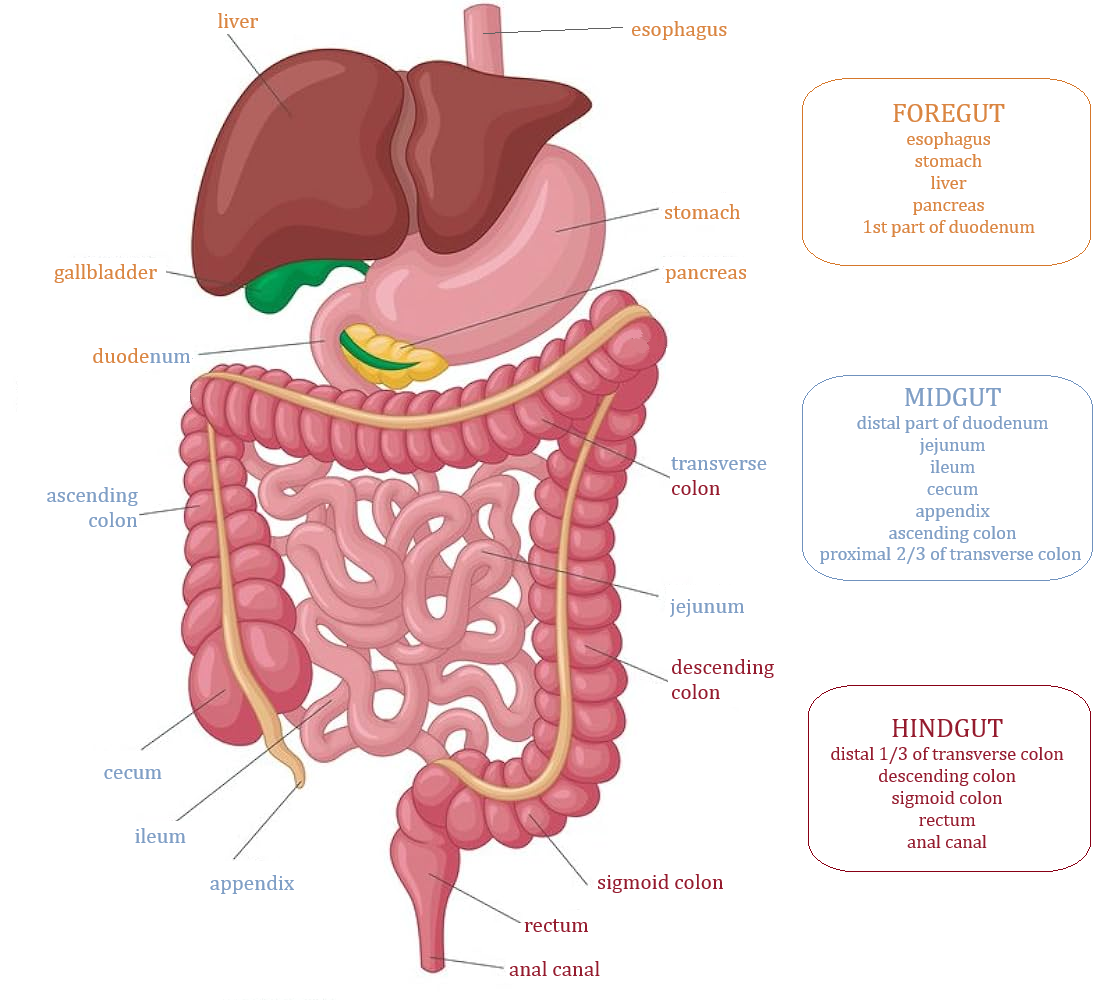}}
\vspace{-1mm}
\caption{Segmentation of the gastrointestinal tract into foregut, midgut, and hindgut regions.}
\label{fig:gi_tract}
\vspace{-2mm}
\end{figure}

The clinical relevance of in-body localization is linked to the spatial complexity of the GI tract and the heterogeneous manifestation of medical conditions across its different regions. While ingestible capsule technologies enable minimally invasive acquisition of visual, biochemical, and physiological data, their diagnostic value remains constrained by the lack of reliable spatial awareness. Without such localization, collected measurements cannot be consistently mapped to anatomical regions, limiting clinical interpretability and reducing their decision-making utility. The GI tract is commonly divided into the foregut, midgut, and hindgut, reflecting both anatomical structure and functional organization~\cite{Embryology, clinicAnatomy}, as shown in Figure~\ref{fig:gi_tract}. This segmentation is clinically relevant because different conditions affect different GI regions and often require region-specific diagnostic interpretation. Figure~\ref{fig:gi_tract} therefore serves as an anatomical overview and as a conceptual map, relating GI regions to localization and sensing requirements.

Conventional localization techniques, including endoscopy and imaging approaches, provide structural information but remain limited by invasiveness, cost, and incomplete accessibility of the tract~\cite{banerjee2012advances,than2012review, bianchi2019localization}. Capsule-based systems address coverage limitations by enabling full traversal, yet introduce new challenges related to localization and spatial interpretation~\cite{bianchi2019localization, vasisht2018body}. Inflammatory bowel diseases (IBD) exhibit distinct spatial distributions: Crohn’s disease (CD) is characterized by discontinuous, spatially heterogeneous ‘skip lesions’ that most commonly involve the terminal ileum and colon but can occur in any segment of the GI tract, whereas ulcerative colitis (UC) presents as continuous inflammation typically restricted to the colon~\cite{Baumgart, ungaro2019treat}. This heterogeneity makes precise regional tracking essential for disease monitoring. Small bowel bleeding and lesion detection are also key clinical applications of capsule endoscopy, where spatial localization is necessary to associate abnormalities with specific anatomical regions, and thus to identify affected segments in structural disorders such as mechanical bowel obstruction, or functional conditions like ileus. Colorectal cancer spans anatomically distinct regions of the large intestine, including both midgut and hindgut segments, and remains a major global health burden~\cite{cancerStats, reviewCRC}. In the hindgut, diverticular disease also requires reliable localization to support lesion differentiation, treatment or follow-up procedures. In all cases, emerging biomarker-based diagnostics, including ctDNA, microRNAs, and protein markers~\cite{ctdna, mirna1, cea11, sept91, biomarkersCRC}, provide valuable signals, but their interpretation critically depends on spatial context.

\begin{table}[t]
\centering
\caption{Representative GI conditions, diagnostic approaches, and localization requirements}
\label{tab:use_cases_summary}
\footnotesize
\setlength{\tabcolsep}{2.5pt}
\resizebox{\columnwidth}{!}{%
\begin{tabular}{@{}l l l l@{}}
\toprule
\textbf{Region} & \textbf{Condition} & \shortstack[l]{\textbf{Key Diagnostics}} & \shortstack[l]{\textbf{Localization} \\ \textbf{Need}} \\
\midrule
Foregut & Esophageal/Gastric Cancer & Endoscopy, imaging, biomarkers & Lesion mapping, staging \\
Midgut, Hindgut & Colorectal Cancer & FOBT, colonoscopy, biomarkers & Lesion differentiation \\
Midgut, Hindgut & IBD (CD, UC) & Endoscopy, biomarkers, imaging & Inflammation tracking \\
Midgut & Obstruction/Ileus & Imaging, lab tests & Obstruction localization \\
Hindgut & Diverticulitis & Imaging, lab tests & Inflammation localization \\
\bottomrule
\end{tabular}%
}
\vspace{-3mm}
\end{table}

The integration of biochemical sensors, microfluidics, and lab-on-chip technologies into ingestible capsules further amplifies the importance of localization~\cite{sensorsgc, biosensorcrc}. The GI environment is inherently heterogeneous, with strong spatial variation in pH, microbiota composition, enzymatic activity, and biomarker concentration. As a result, biochemical measurements obtained by ingestible sensors require spatial localization to support meaningful interpretation. Table~\ref{tab:use_cases_summary} summarizes representative GI disorders, their diagnostic modalities, and corresponding localization requirements. As shown, different applications impose distinct localization constraints depending on the targeted pathology and sensing modality.

These use cases impose several fundamental requirements on in-body localization systems. Localization accuracy must be sufficient to distinguish clinically relevant anatomical regions, typically at the centimeter scale, while maintaining reliable operation in highly lossy and heterogeneous electromagnetic environments, where attenuation, multipath propagation, frequency-dependent absorption and capsule orientation variability significantly affect RF signal behavior~\cite{gabriel1996dielectric, lodato2014numerical}. Moreover, localization systems must support continuous operation to track capsule movement over extended periods while complying with strict size and energy constraints, favoring passive or low-power designs. Within this context, RF-based backscatter localization offers a promising trade-off between energy efficiency, scalability, and system complexity, while also introducing challenges, which are analyzed in this work.

%% file: related_works.tex
\vspace{-1mm}
\section{Related Work}
 
Localization and sensing of in-body devices have been studied in the context of wireless capsule endoscopy and minimally invasive diagnostics. Early surveys highlight a broad spectrum of approaches, including magnetic tracking, imaging-based techniques, inertial sensing, and RF-based methods~\cite{than2012review, bianchi2019localization}. While these approaches offer complementary advantages, none simultaneously achieves high accuracy, scalability, low invasiveness, and continuous operation across the GI tract. Magnetic localization systems can achieve high accuracy under controlled conditions but require bulky hardware and careful calibration, while imaging techniques such as CT and MRI provide high-resolution anatomical information but are unsuitable for continuous tracking due to cost, radiation exposure, and limited temporal resolution~\cite{MRIandCT}. Endoscopic techniques remain the clinical gold standard, but are inherently invasive and cannot provide full-tract coverage~\cite{banerjee2012advances,than2012review, bianchi2019localization}.
 
RF-based approaches have emerged as a promising alternative due to their ability to operate non-invasively and continuously. However, RF propagation in biological tissues is fundamentally challenging, exhibiting strong attenuation, frequency-dependent absorption, and complex multipath effects driven by heterogeneous dielectric properties~\cite{gabriel1996dielectric, dove2014analysis}. Experimental investigations of implanted \ac{RFID} systems further confirm the difficulty of performing reliable signal transmission through human tissue, particularly at higher frequencies~\cite{lodato2014numerical}. Recent efforts have explored AI-assisted wearable antenna arrays to localize active endoscopic capsules in multi-layer tissue phantoms~\cite{hasnain2026ai}, as well as soft magnetic microrobots integrated with flexible micro-antennas for remote sensing~\cite{gao2025soft}, addressing key technological bottlenecks summarized in recent capsule robotics reviews~\cite{cao2024robotic}. Beyond communication and localization, RF and microwave sensing techniques have been explored for characterizing biological materials and enabling non-invasive diagnostics, leveraging variations in dielectric properties to infer physiological conditions, ranging from non-contact vital sign monitoring under interference~\cite{chang2025dailybeat} to penetrative microwave imaging for anatomical feature extraction~\cite{song2026ossi}. In particular, microwave imaging approaches have been proposed to localize in-body RF sources by reconstructing the electromagnetic response of the surrounding medium~\cite{chandra2015microwave}, while hybrid systems combining RF sensing with image processing have been investigated to improve localization accuracy in capsule endoscopy~\cite{geng2015hybrid, geng2016hybrid}. While these approaches provide spatial and multimodal information, they rely on active onboard power, controlled measurement setups, dense sensor deployments, complex mechanical scanning, or additional sensing modalities, limiting their applicability in realistic in-body environments.
 
A body of work relies on computational modeling, theoretical analysis, and advanced signal processing to evaluate RF localization performance~\cite{khan2019review, ye2014crlb, pahlavan2012rf, pourhomayoun2014sparsity}. These approaches provide valuable insight into electromagnetic interactions and establish performance bounds, such as Cramér–Rao bounds for \ac{RSS}- and \ac{ToA}-based localization or sparsity-driven estimators. However, they depend on simplified anatomical models, idealized boundary conditions, and assumptions about material properties and measurement noise. In contrast, experimental studies are primarily conducted in partially controlled or uncontrolled environments (e.g.,~\cite{vives2025pimrc}), where interference and multipath obscure the underlying physical behavior of RF signals. As a result, there remains a lack of systematic and controlled experimental evaluation across materials, frequencies, and spatial configurations, which is necessary to bridge the gap between theoretical limits and real-world performance.

We address this gap by introducing a controlled experimental framework for RF-based in-body sensing. Unlike recent state-of-the-art systems that rely on active transmissions or environment-specific machine-learning models~\cite{hasnain2026ai, cao2024robotic}, our work isolates the fundamental physical propagation limits of a passive, battery-free backscatter architecture. By evaluating physics-based multi-frequency phase estimators, we show where multi-frequency aggregation reduces depth-axis phase ambiguity (in free space and, with held-out frequency-pair selection, in chicken) and where it provides no significant benefit (in pork and along the lateral axis). Rather than focusing solely on localization accuracy, we use localization as a probe to analyze the underlying behavior of RF signals in biological media, enabling a systematic characterization of signal attenuation, phase stability, and frequency-dependent effects. This provides new insight into the fundamental limits of RF-based in-body sensing systems under controlled ex-vivo conditions, offering an empirical baseline that complements highly integrated active tracking systems.

Compared with recent state-of-the-art systems, our work differs in device type, power source, and tissue model. Active capsule localization systems, for example~\cite{hasnain2026ai}, track a transmitting capsule in multi-layer tissue phantoms using wearable antenna arrays and learned models, which requires onboard power and training data. In contrast, we localize a passive, battery-free backscatter device with physics-based estimators in chicken and pork tissue slabs. Because of these differences, the reported localization errors of the two families of systems are not directly comparable, and our results should be read as an empirical baseline for passive in-body sensing rather than as a ranking against active systems.

%% file: methodology.tex
\vspace{-1mm}
\section{Evaluation Framework and Methodology}
\label{sec:framework}

\begin{figure}[t]
\centering
\includegraphics[width=0.98\linewidth]{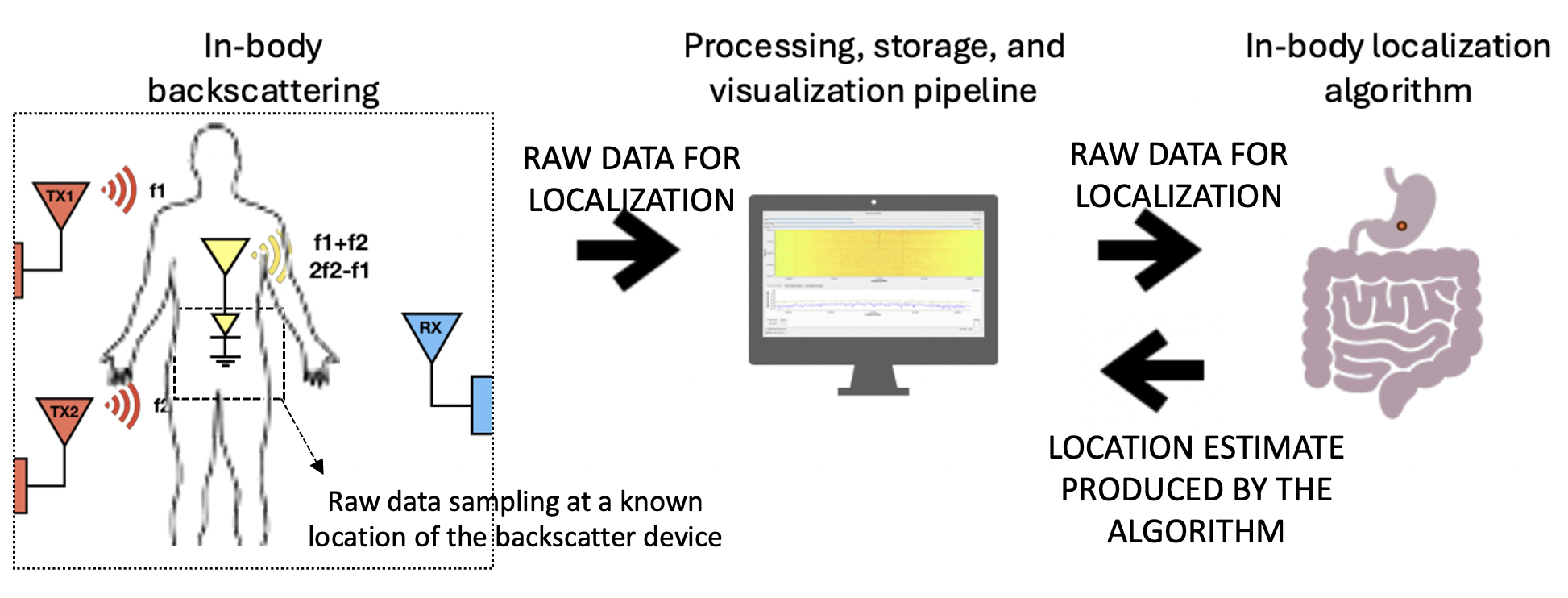}
\vspace{-1mm}
\caption{End-to-end RF-based in-body localization framework, including backscatter signal generation, controlled data acquisition, signal processing, and position estimation.}
\label{fig:system_overview}
\vspace{-3mm}
\end{figure}

This section presents the experimental framework used to evaluate RF-based in-body localization. The framework captures the complete pipeline from signal generation to position estimation, enabling controlled and reproducible measurements across materials, frequencies, and spatial configurations.
Figure~\ref{fig:system_overview} provides an overview of the system workflow, illustrating the interaction between backscatter signal generation, controlled acquisition, feature extraction, and localization.

\vspace{-1mm}
\subsection{Controlled Experimental Environment}

The evaluation is conducted in a controlled electromagnetic environment to enable reproducible and high-fidelity characterization of RF-based in-body localization. All measurements are performed inside an anechoic chamber, which suppresses external environmental interference and minimizes uncontrolled room-level multipath propagation. This ensures that any observed signal variations or multipath artifacts are driven by the experimental parameters and the target material boundaries rather than reflections from the room. Unlike our earlier study in an uncontrolled environment~\cite{vives2025pimrc}, the measurements reported here come from a new campaign in an anechoic chamber with an improved setup.

\begin{figure}[!t]
\centering
\includegraphics[width=0.95\columnwidth]{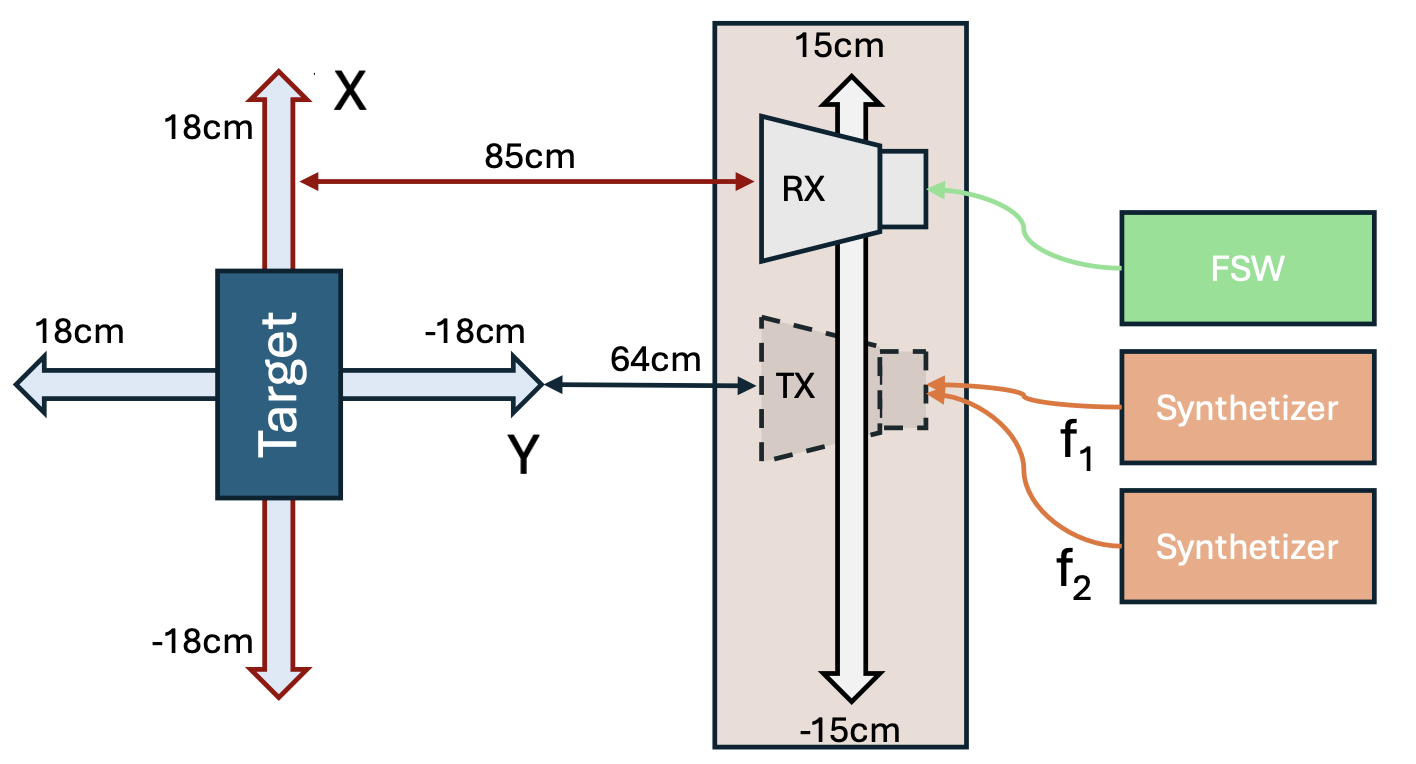}
\vspace{-1mm}
\caption{Schematic representation of the experimental setup inside the anechoic chamber.}
\label{fig:anechoic-setup}
\vspace{-3mm}
\end{figure}

As illustrated in Figure~\ref{fig:anechoic-setup}, the setup consists of a dual-tone transmission system, a backscatter-based in-body device, and a synchronized reception and acquisition chain. Two frequency synthesizers generate continuous-wave signals at $f_1 = 830$~MHz and $f_2 = 870$~MHz (the ReMix configuration~\cite{vasisht2018body}), each with an output power of 10~dBm. These signals are combined through an RF combiner and radiated by a fixed horn antenna.

The in-body device emulates a gastric capsule and integrates a Taoglas PC30 patch antenna connected to a custom-designed PCB with an Infineon SC79 Schottky diode to induce non-linear mixing. The capsule is embedded within the target material, which is mounted on a motorized linear stage, enabling precise positioning along both horizontal and vertical axes.
The backscattered signal is captured by a horn receiving antenna (moved to five positions to emulate a linear array) connected to a Rohde \& Schwarz FSW signal and spectrum analyzer, which performs IQ demodulation to extract amplitude and phase information. To ensure phase coherence, all RF components share a common 10~MHz reference clock, while the acquisition process is fully automated via a control routine coordinating motor positioning, frequency selection, and data recording.

The transmission and receiver parameters are summarized in Table~\ref{tab:params}. Signal acquisition is performed with a Rohde \& Schwarz FSW-43 signal analyzer operating with a processing floor of $-120$~dBV, corresponding to $-107$~dBm across the 50~$\Omega$ input port with $\epsilon = 10^{-12}~\text{V}^2$ regularization. The target device traverses a $[-180, 180]~\text{mm}$ scanning volume, establishing a dynamic propagation distance that tests the limits of signal recovery against this $-120$~dBV threshold.

\begin{table*}[t]
\centering
\caption{Experimental parameters.}
\vspace{-1mm}
\label{tab:params}
\footnotesize
\setlength{\tabcolsep}{4pt}
\begin{tabular}{@{}l p{0.78\textwidth}@{}}
\toprule
\multicolumn{2}{@{}c}{\textbf{Excitation and acquisition}} \\
Excitation tones & $f_1 = 830$~MHz and $f_2 = 870$~MHz (ReMix configuration~\cite{vasisht2018body}), continuous wave, 10~dBm per tone, combined with an RF combiner (insertion loss $\approx 3.5$~dB) \\
Transmit antenna & Fixed wideband horn antenna, gain $\approx 10$~dBi; in the antenna plane, centered laterally, mounted below the receive rail (Figure~\ref{fig:anechoic-setup}) \\
Receive antenna & Single wideband horn antenna, gain $\approx 10$~dBi, in the same plane, moved laterally to five positions within $[-150, 150]$~mm (75~mm spacing) to emulate a 5-element linear array \\
Cables & Cable loss $\approx 1$~dB per chain \\
Receiver & Rohde \& Schwarz FSW-43, IQ acquisition, 50~$\Omega$ input, IF/RBW 10~kHz, IQ sample rate 1~MHz, 1001 complex samples per configuration, common 10~MHz reference clock \\
Processing floor & $-120$~dBV ($-107$~dBm at 50~$\Omega$), set by $\epsilon = 10^{-12}$~V$^2$; the receiver noise floor was not measured \\
Target scan & $[-180, 180]$~mm in 10~mm steps along $x$ and $y$ (37 positions per axis; the calibration position is excluded, leaving $n = 36$); the target is 850 mm from the antenna plane in the lateral scan and 640–1000 mm (64 cm minimum distance in (Figure~\ref{fig:anechoic-setup}), center at 820 mm) in the depth scan  \\
Evaluated components (MHz) & 790 ($2f_1 - f_2$), 910 ($2f_2 - f_1$), 1620 ($3f_1 - f_2$), 1660 ($2f_1$), 1700 ($f_1 + f_2$), 1740 ($2f_2$), 1780 ($3f_2 - f_1$) \\
\midrule
\multicolumn{2}{@{}c}{\textbf{Tag and samples}} \\
Backscatter tag & Taoglas PC30 patch antenna and Infineon SC79 Schottky diode on a custom PCB; fixed orientation and polarization; embedded inside the sample (pork shown in the inset of Figure~\ref{fig:chamber_setup}) \\
Patch (reference) & Free space, no tissue \\
Chicken & 15~mm of muscle; relative permittivity 54.81~\cite{gabriel1996dielectric, itis_database} \\
Pork & 10~mm of fat (relative permittivity 5.447) over 20~mm of muscle (54.81)~\cite{gabriel1996dielectric, itis_database} \\
Dielectric data & Literature values, constant over frequency and lossless in the localization model; not measured on the samples \\
Preparation & Purchased refrigerated from a supermarket, kept in a regular refrigerator for several hours, then about 1~h at about 23\,\textdegree C \\
\bottomrule
\end{tabular}
\vspace{-4mm}
\end{table*}

\begin{figure}[t]
\centerline{\includegraphics[width=0.95\columnwidth]{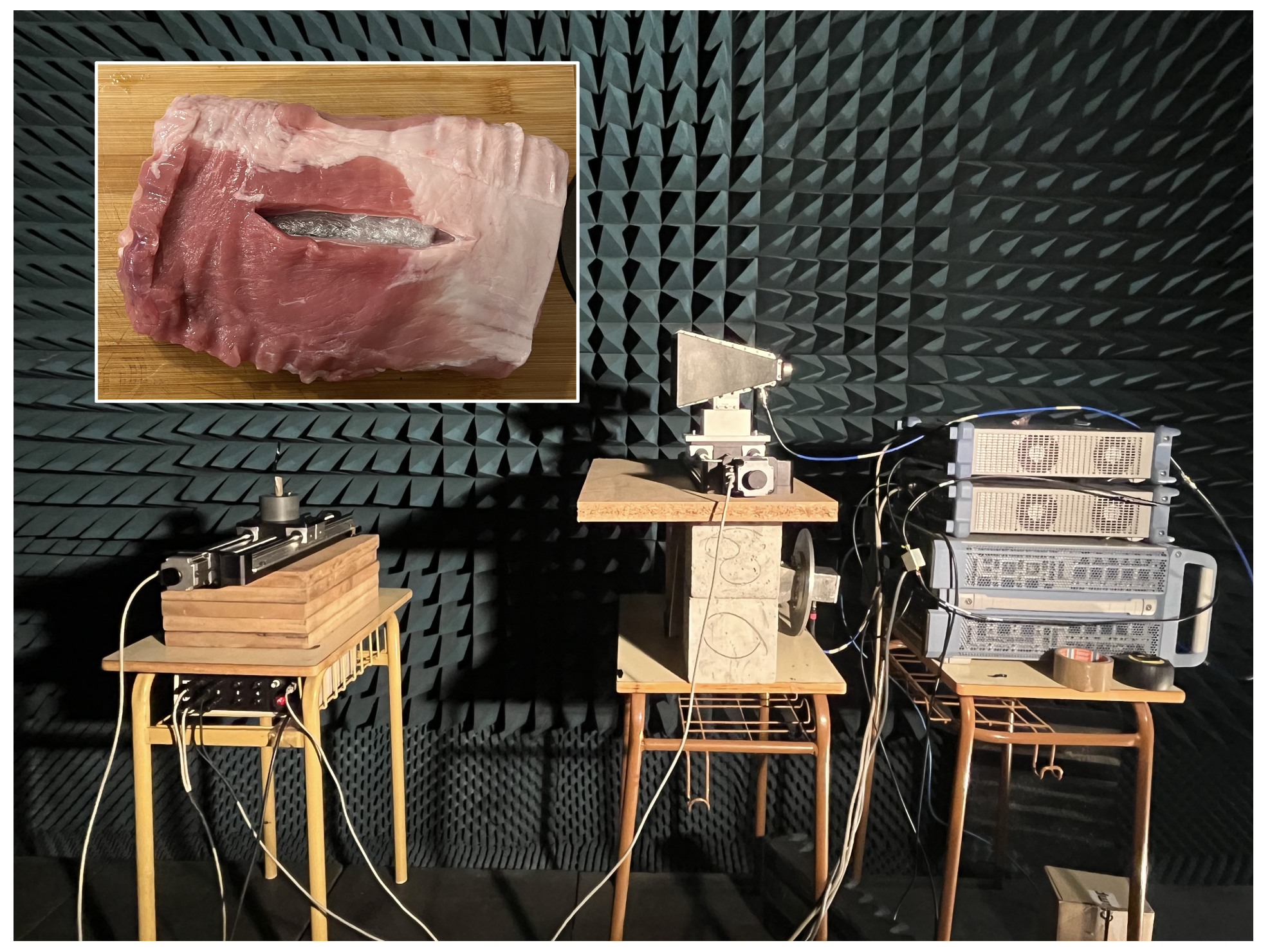}}
\vspace{-1mm}
\caption{The experimental testbed inside the anechoic chamber. The setup features the motorized linear translation stage (left) used to precisely control the target position, the receiving horn antenna on its motorized stage with the transmitting horn antenna below it (center), and the synchronized RF equipment rack (right). \textbf{Inset:} A biological tissue surrogate (pork) with the target tag embedded, demonstrating the controlled measurement conditions.}
\label{fig:chamber_setup}
\vspace{-3mm}
\end{figure}

Figure~\ref{fig:chamber_setup} shows the physical implementation of this framework inside the anechoic chamber. The photograph captures the precision motorized linear stage (left), the receiving horn antenna on its motorized stage with the transmitting horn antenna below it (center), and the synchronized data acquisition rack (right), along with an inset demonstrating how the target tag is embedded within the tissue surrogate to isolate fundamental propagation effects.

\subsection{Backscatter-Based Signal Generation and Data Acquisition}

The system relies on a passive in-body backscatter device based on non-linear mixing, inspired by ReMix~\cite{vasisht2018body}. Two continuous-wave tones, radiated by a single transmit antenna, illuminate the device at frequencies $f_1$ and $f_2$, generating distinct harmonic and intermodulation components such as $f_1 + f_2$ and $2f_2 - f_1$. 
This mechanism separates the weak backscattered signal from overwhelming direct reflections generated by the transmitters, improving robustness in highly attenuating and heterogeneous propagation environments. 
The two tones are $f_1 = 830$ MHz and $f_2 = 870$ MHz. The non-linear Schottky diode on the in-body device mixes these continuous-wave signals, generating distinct harmonic and intermodulation products that separate the weak backscattered signal from direct reflections. The evaluated frequency set $\{790, 910, 1620, 1660, 1700, 1740, 1780\}$ MHz corresponds to these products. Specifically, $1700$ MHz represents the sum $f_1 + f_2$, while $790$ MHz and $910$ MHz correspond to the third-order intermodulation products $2f_1 - f_2$ and $2f_2 - f_1$, respectively. Higher frequencies $1660$ MHz and $1740$ MHz correspond to the second harmonics $2f_1$ and $2f_2$, while  1620 and 1780 MHz correspond to $3f_1 - f_2$ and $3f_2 - f_1$, respectively. 
By extracting these specific components, the system isolates the backscattered signal across a broad frequency aperture using a dual-tone excitation.

Crucially, the phase accumulation of these scattered signals scales distinctly depending on the harmonic order (e.g., scaling with a baseline $f_0$ versus $2f_0$). Measurements are collected using a structured spatial sampling procedure, where the device is placed at known positions within the measurement volume and signals are recorded across multiple frequencies and antenna configurations.
To emulate in-body conditions, experiments are conducted using different materials, including free space (the Patch reference), chicken, and pork. These materials introduce increasing levels of attenuation and dielectric contrast, enabling systematic evaluation of RF propagation under progressively more challenging boundary conditions. To explicitly decouple the impacts of biological tissue attenuation and boundary-induced multipath reflections from standard system measurement noise, unobstructed free-space measurements (referred to as the reference Patch configuration) serve as the baseline control experiment. By benchmarking all tissue surrogate results against this control, the severe phase distortions and signal collapse observed can be confidently attributed to the physical propagation limits of the biological media rather than baseline hardware noise.

The biological surrogates were purchased refrigerated from a supermarket, kept in a regular refrigerator for several hours, and then left at room temperature (approximately 23\,\textdegree C) for one hour before the RF measurements, so that they could reach thermal equilibrium with the chamber. Theoretical dielectric properties for these specific tissue types and geometries (e.g., 15~mm muscle for chicken, 10~mm fat, and 20~mm muscle for pork) at the evaluated sub-2 GHz frequencies were taken from~\cite{gabriel1996dielectric, itis_database}.
The localization model uses constant relative permittivities of 54.81 for muscle and 5.447 for fat, taken from the literature~\cite{gabriel1996dielectric, itis_database}, and neglects conductivity. We used the muscle value for the chicken and for the muscle layer of the pork, and the fat value for the fat layer of the pork. The dielectric properties of the samples were not measured, so sample-to-sample variation, for example in fat and water content, was not characterized. Orientation effects in muscle are reported only below 10\,MHz~\cite{gabriel1996dielectric} and are hence not expected to affect the measurements.
The chicken muscle and the pork fat and muscle layers approximate the soft-tissue layers between a capsule and an external receiver. For comparison, at 1.4\,GHz the relative permittivity and conductivity of the stomach and intestinal walls are 56--64 and 1.3--2.4\,S/m, close to those of muscle (54.1 and 1.14\,S/m)~\cite{itis_database}. The slabs are planar, with at most two layers (fat and muscle in pork), and do not reproduce organ geometry or curvature.

\subsection{Dataset Description}

The dataset captures RF propagation across a multi-dimensional parameter space and supports reproducible benchmarking of localization techniques, as illustrated in Table~\ref{tab:dataset}. Measurements are performed for three material categories: a reference configuration (\textit{Patch}) and two biological tissues (\textit{Chicken} and \textit{Pork}), each exhibiting distinct electromagnetic properties that affect signal attenuation and phase behavior.

Data acquisition spans multiple frequency components, specifically $\{790, 910, 1620, 1660, 1700, 1740, 1780\}$~MHz, enabling analysis of frequency-dependent propagation effects. Spatial sampling is performed along two axes ($x$ and $y$), with target positions ranging from $[-180, 180]$~mm in 10~mm increments (37 positions per axis, of which the calibration position is excluded from the error statistics, leaving $n=36$) and a single receiving horn antenna moved to five discrete locations within $[-150, 150]$~mm.
For each configuration, 1001 complex temporal samples are recorded, from which the signal power ($P_{\text{dB}}$) and phase ($\phi$) at the receiver input port are derived as:
\begin{equation}
P_{\text{dB}} = 10 \log_{10}\left(|I + jQ|^2 + \epsilon\right),
\end{equation}
\begin{equation}
\phi = \angle(I + jQ) \pmod{360^\circ},
\end{equation}
where $I$ and $Q$ are the factory-calibrated in-phase and quadrature baseband voltages in Volts (reported in $\mu\text{V}$ in Table~\ref{tab:dataset}) across the Rohde \& Schwarz FSW-43 analyzer's $Z_0 = 50~\Omega$ input impedance, and $\epsilon = 10^{-12}~\text{V}^2$ is a regularization constant that prevents $\log_{10}(0)$ singularities and establishes the $-120$~dBV processing floor, which is not a measured receiver noise floor. Converting $P_{\text{dB}}$ ($\text{dBV}$) into absolute power in $\text{dBm}$ at the $50~\Omega$ instrument port requires only a constant impedance offset, $P_{\text{dBm}} = 10\log_{10}(|I+jQ|^2 / (Z_0 \cdot 1~\text{mW})) = P_{\text{dB}} + 13.01~\text{dB}$. Because this $+13.01~\text{dB}$ offset applies equally to the signal and the processing floor, relative SNR margins are invariant, and unshifted $P_{\text{dB}}$ values are reported in Table~\ref{tab:dataset} from the public dataset.

\subsection{Processing and Localization Pipeline}

The acquired signals are processed to extract amplitude and phase information across frequencies, which serve as inputs for localization. Calibration compensates for hardware-induced offsets and static propagation effects, ensuring consistency across measurements. These features are then used by localization algorithms to estimate the position of the in-body device, leveraging both harmonic combination and calibrated multi-frequency approaches.
The framework enables comparison of these methods under identical experimental conditions, allowing isolation of the impact of signal quality, material boundaries, and algorithmic design on performance.

It is important to note that the baseline mathematical model employed in this localization framework assumes a dominant direct-path (line-of-sight) signal traversing a homogeneous medium. While this baseline formulation is computationally efficient and effectively captures the necessary multi-frequency phase alignment, it inherently assumes a boundary-free propagation environment. Consequently, it leaves strong specular reflections unmodeled (e.g., the ones occurring at the dielectric interface between the air and tissue surface). The impact of these unmodeled multipath reflections on phase stability and spatial estimation is systematically assessed in the subsequent experimental results.

\begin{table}[t!]
\centering
\caption{Representative extract of the backscatter dataset.}
\label{tab:dataset}
\footnotesize
\setlength{\tabcolsep}{2.5pt}
\resizebox{\columnwidth}{!}{%
\begin{tabular}{@{}l c c r r r r r r@{}}
\toprule
\textbf{Category} & \textbf{Axis} & \textbf{Freq} & \shortstack{\textbf{Target} \\ \textbf{Pos}} & \shortstack{\textbf{Ant.} \\ \textbf{Pos}} & \shortstack{\textbf{I} \\ \textbf{($\mu$V)}} & \shortstack{\textbf{Q} \\ \textbf{($\mu$V)}} & \shortstack{\textbf{Power} \\ \textbf{(dBV)}} & \shortstack{\textbf{Phase} \\ \textbf{($^\circ$)}} \\
\midrule
Baseline & Static & 790  & N/A  & N/A  & $-0.102$ & $0.204$  & $-119.779$ & $116.565$ \\
Patch    & x      & 910  & $-180$ & $-150$ & $3.014$  & $2.493$  & $-107.878$ & $39.588$  \\
Chicken  & y      & 1700 & $0$    & $0$    & $-0.169$ & $-2.233$ & $-112.208$ & $265.684$ \\
Pork     & y      & 1780 & $180$  & $150$  & $-0.294$ & $-0.168$ & $-119.529$ & $209.745$ \\
\bottomrule
\end{tabular}%
}
\vspace{-2mm}
\end{table}

%% file: remix.tex
\section{Representative Localization Approaches}
\label{sec:algorithms}

To demonstrate the capabilities of the proposed framework, we utilize two representative localization approaches that leverage different frequency-utilization and search strategies, i.e., a physics-driven approach based on harmonic phase analysis and a multi-frequency calibrated phase-matching baseline. These methods are used not as primary contributions, but as tools to probe the information content and limitations of RF signals in biological environments.

\subsubsection{Harmonic Phase-based Localization (ReMix)}

The first approach builds upon ReMix~\cite{vasisht2018body, vives2025pimrc}, which exploits the non-linear behavior of a diode-based backscatter device to generate harmonic and intermodulation components. These components exhibit reduced sensitivity to strong reflections at the air--skin interface and enable more robust signal extraction in in-body scenarios. Localization is performed by analyzing the phase of the received harmonic signals, where the propagation path between the transmitting antenna, the in-body device, and the receiver is modeled as a multi-layer medium with material-specific dielectric properties. Under this model, the phase of each harmonic component encodes the effective propagation distance, which depends on both geometric configuration and material-dependent wave velocity.

Given multiple transmit--receive paths and frequency components, the problem is formulated in ReMix as a non-linear optimization task, where the position of the backscatter device is estimated by minimizing the discrepancy between measured phase values and those predicted by the propagation model. While this approach captures the underlying physical propagation mechanisms, its performance depends on the accuracy of the assumed material parameters and the stability of phase measurements. In this work, the algorithm is implemented using the experimentally acquired IQ data, with carrier frequencies, harmonic components, antenna positions, and material properties configured according to the experimental scenario, and evaluated against ground truth positions. In our implementation, the problem is solved as a calibrated grid search. The measured phases $\phi$ of the sum component ($f_1+f_2$, 1700~MHz) and $\psi$ of the intermodulation component ($2f_1-f_2$, 790~MHz) are combined into $\phi+\psi$ and $2\phi-\psi$, which behave as phases at $3f_1$ and $3f_2$ (2490 and 2610~MHz). Their differences relative to the calibration position $p=0$ are compared with the modeled ones by minimizing the residual of Eq.~(\ref{eq:cost}) over a one-dimensional grid (1~mm steps over the search range $[-200, 200]$~mm), after which each of the ten lowest-cost local minima is refined on a 0.5~mm grid within $\pm 5$~mm and the best is kept. 

Furthermore, to overcome the inherent sensitivity of single frequency pairs to tissue-specific phase wrapping, we evaluate an ensemble-based extension. To evaluate this approach without optimistic in-sample bias, we employ a 4-fold contiguous spatial cross-validation strategy. The target positions ($n=36$, excluding the calibration position) are divided into four contiguous blocks. For each test block, we rank all 21 possible frequency pairs based on their median localization error evaluated exclusively on the remaining three training blocks. The top five pairs are selected, and their individual estimates for the test block are aggregated using a trimmed mean (discarding the highest and lowest estimates). This held-out evaluation estimates how well the method generalizes to unseen spatial positions, though it inherently relies on calibration data with known ground-truth labels from that specific tissue and axis.

\subsubsection{Multi-frequency Calibrated Phase Matching}

To complement the harmonic-based approach, we consider a multi-frequency calibrated phase-matching baseline. This method estimates the spatial position of the in-body device by minimizing the complex-domain residual between measured and modeled phase without relying on non-linear intermodulation. The algorithm computes the modeled phase difference on a candidate grid as
\begin{equation}
\Delta\phi_{\text{model}}(p) = -\frac{2\pi f}{c} \cdot (D(p) - D(0))
\label{eq:phi_model}
\end{equation}
and minimizes the cost function
\begin{equation}
\sum \left|e^{j\Delta\phi_{\text{meas}}} - e^{j\Delta\phi_{\text{model}}}\right|^2.
\label{eq:cost}
\end{equation}
Here, $\Delta\phi_{\text{meas}}$ is the measured phase difference relative to the calibration position $p=0$, $f$ is the frequency of the processed component, $c$ is the speed of light, and the sum runs over the receiving antennas and frequency components, with each term weighted by the linear received power of that antenna--frequency measurement, normalized to the strongest one at the same target position. $D(p)$ represents the total effective distance from the fixed transmitter to the target and from the target to the receiver array, where the path inside the tissue slab is computed with Snell's law at each interface and weighted by the refractive index $\sqrt{\epsilon_r}$ of each layer, using the constant, lossless permittivities of Section~\ref{sec:framework}. The slab is assumed to end at the target (the target lies behind the full slab thickness) and to move with it, which is a modeling assumption rather than a measured tag depth. The same distance model is used by both estimators, and free space is used for the Patch reference, and the system is calibrated at the reference position $p=0$ to absorb hardware-induced offsets and static propagation effects.The constant part of the tissue delay also cancels in this calibration, so the estimates are largely insensitive to the assumed slab thicknesses.
Rather than relying on explicit non-linear solvers, we employ a hierarchical coarse-to-fine search strategy. Initially, the two lowest frequencies (790 and 910~MHz) are used to establish an unambiguous coarse position estimate: the cost is evaluated on a 1~mm grid over $[-200, 200]$~mm, and their beat period, $c/(2\cdot 120~\text{MHz}) = 1250$~mm, exceeds the search range, so the global minimum is taken. Subsequently, all seven available frequencies (i.e., $\{790, 910, 1620, 1660, 1700, 1740, 1780\}$~MHz) are incorporated in the refinement stage to refine the position estimate on a 0.5~mm grid within about $\pm 42$~mm of the coarse estimate (half the shortest single-frequency wrap period, $c/(2\cdot 1780~\text{MHz}) \approx 84$~mm), followed by a $\pm 2$~mm refinement on a 0.25~mm grid. Unlike ReMix, this baseline focuses on linear phase-matching across a wide frequency aperture, relying on geometric distance calculations to estimate position.

To address severe mirror ambiguities that arise along the depth axis, we also introduce a \textit{per-antenna voting} enhancement to this baseline. Rather than relying solely on the aggregate phase residual across the receiver array, this mechanism evaluates the consistency of the residuals on a per-antenna basis. By applying a penalty to the variance of these individual costs, the voting mechanism prioritizes candidate positions where all antennas strongly agree, effectively disambiguating the true target position from symmetric multipath ghosts.

\subsubsection{Performance Metrics}

Both approaches are evaluated using the same dataset and experimental configurations to ensure a fair and consistent comparison. For each measurement instance, the estimated position is compared to the ground truth provided by the motorized positioning system, and performance is quantified using the Euclidean localization error. Because each scan is one-dimensional (the other coordinate of the target is fixed and known, Section~\ref{sec:framework}) and both estimators search only along the scanned axis, this equals the absolute error along that axis.

\begin{figure*}[t]
\centering
\includegraphics[width=0.85\linewidth]{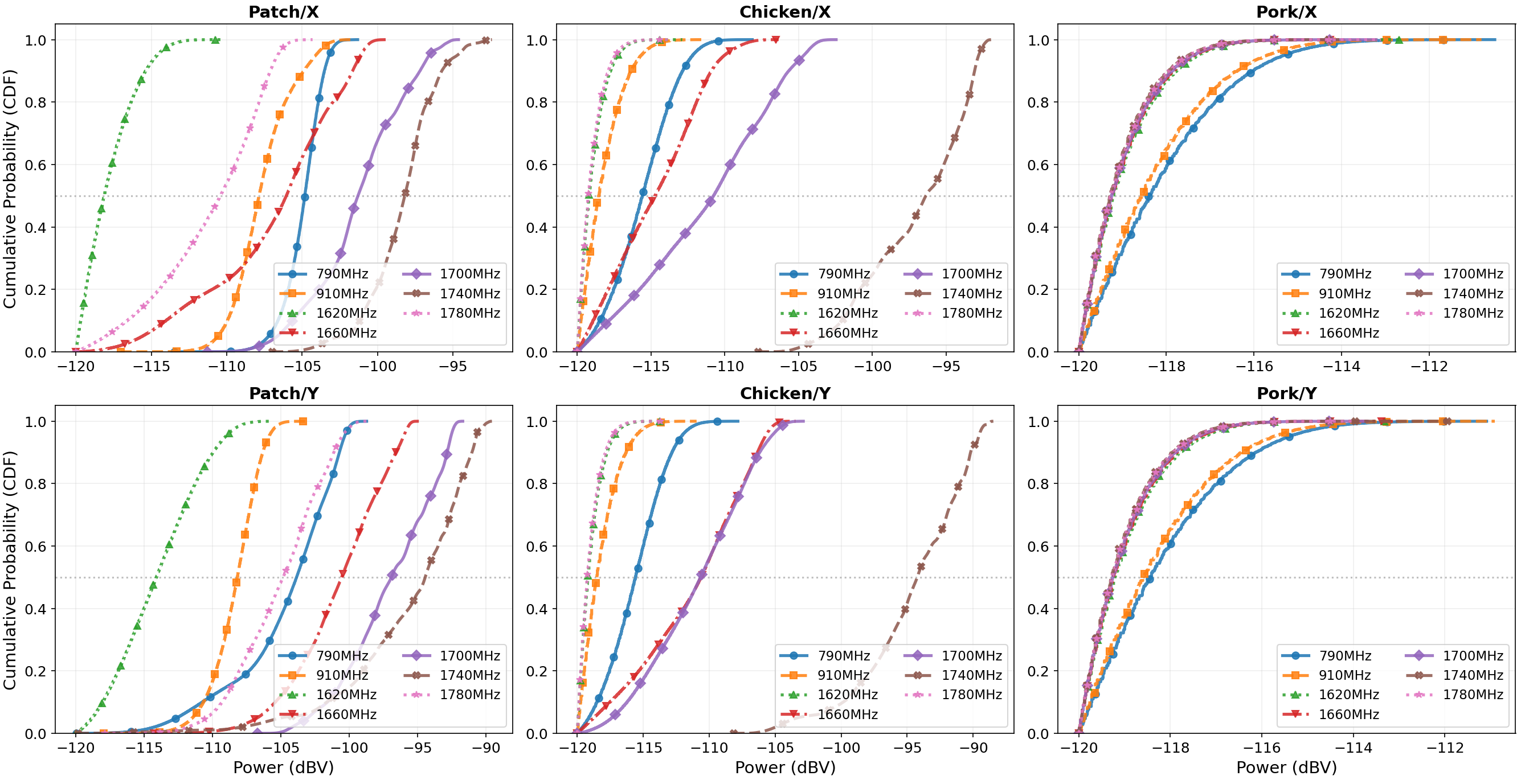}
\vspace{-1mm}
\caption{Distribution of received power across all antennas, frequencies, and positions for different materials and spatial axes.}
\label{fig:power_distribution}
\vspace{-3mm}
\end{figure*}

In addition to average error, we analyze the distribution of errors across spatial axes and configurations to identify systematic biases and anisotropic behavior, enabling a more detailed characterization of algorithm performance beyond aggregate metrics. This benchmarking setup provides direct insight into the trade-offs between frequency utilization, search strategy robustness, and accuracy in RF-based in-body localization under controlled conditions.

%% file: results.tex
\section{Experimental Insights}
\label{sec:results}

This section presents the experimental results, progressing from signal-level characterization to localization performance, and finally to the impact of algorithmic improvements.

\subsection{Signal Quality and Model Consistency}

We first analyze the quality of the received backscatter signal across materials and frequencies. As shown in Figure~\ref{fig:power_distribution}, which plots the Cumulative Distribution Function (CDF) of the signals, a clear degradation trend emerges as increasingly lossy media are introduced. In the reference (or patch) condition, the received signal spans approximately $-105$ to $-100$~dBV, maintaining a margin of 15--20~dB above the processing floor ($-120$~dBV), which enables stable phase estimation. In the chicken configuration, the signal drops to $-115$ to $-110$~dBV, reducing this margin to 5--10~dB and partially degrading signal quality. In pork, the signal collapses to $-119$ to $-118$~dBV, effectively reaching the processing floor and exhibiting minimal spatial variation.

\begin{figure*}[t]
\centering
\includegraphics[width=0.87\linewidth]{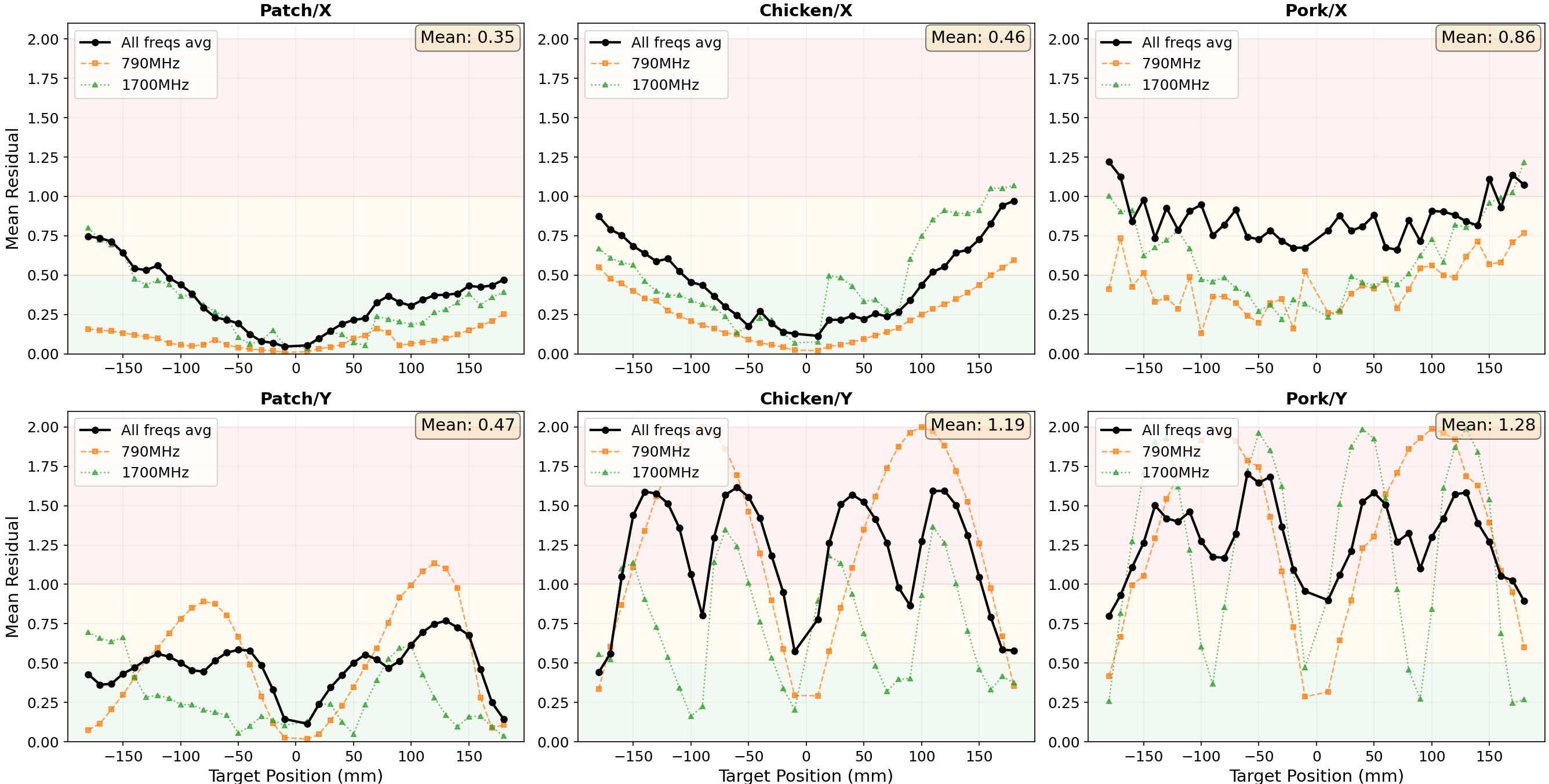}
\caption{Phase residual between measured and model-predicted phase differences across positions and materials.}
\label{fig:phase_residuals}
\vspace{-3mm}
\end{figure*}

This degradation has an impact on phase reliability, though the underlying mechanism is geometrically driven rather than purely attenuation-based. Figure~\ref{fig:phase_residuals} shows the residual between measured and modeled phase differences, averaged across all receiving antennas at each position. This residual is computed as the magnitude of the complex difference between the measured and modeled unit phasors ($|e^{j\Delta\phi_{meas}} - e^{j\Delta\phi_{model}}|$). Under this metric, a value of 0 indicates perfect phase alignment, while a maximum value of 2 indicates completely out-of-phase signals ($180^\circ$ error). 
We consider residuals below 0.5 to be an indicator of strong signal reliability, as this threshold corresponds to an average phase deviation of less than  $30^\circ$ (derived from the magnitude of the complex difference between two unit phasors, $R = \sqrt{2 - 2\cos(\Delta\theta)}$, where $R = 0.5$ yields $\Delta\theta \approx 28.95^\circ$), ensuring the signal remains sufficiently coherent to avoid severe localization ambiguities. 

\begin{figure*}[t]
\centering
\includegraphics[width=0.56\linewidth]{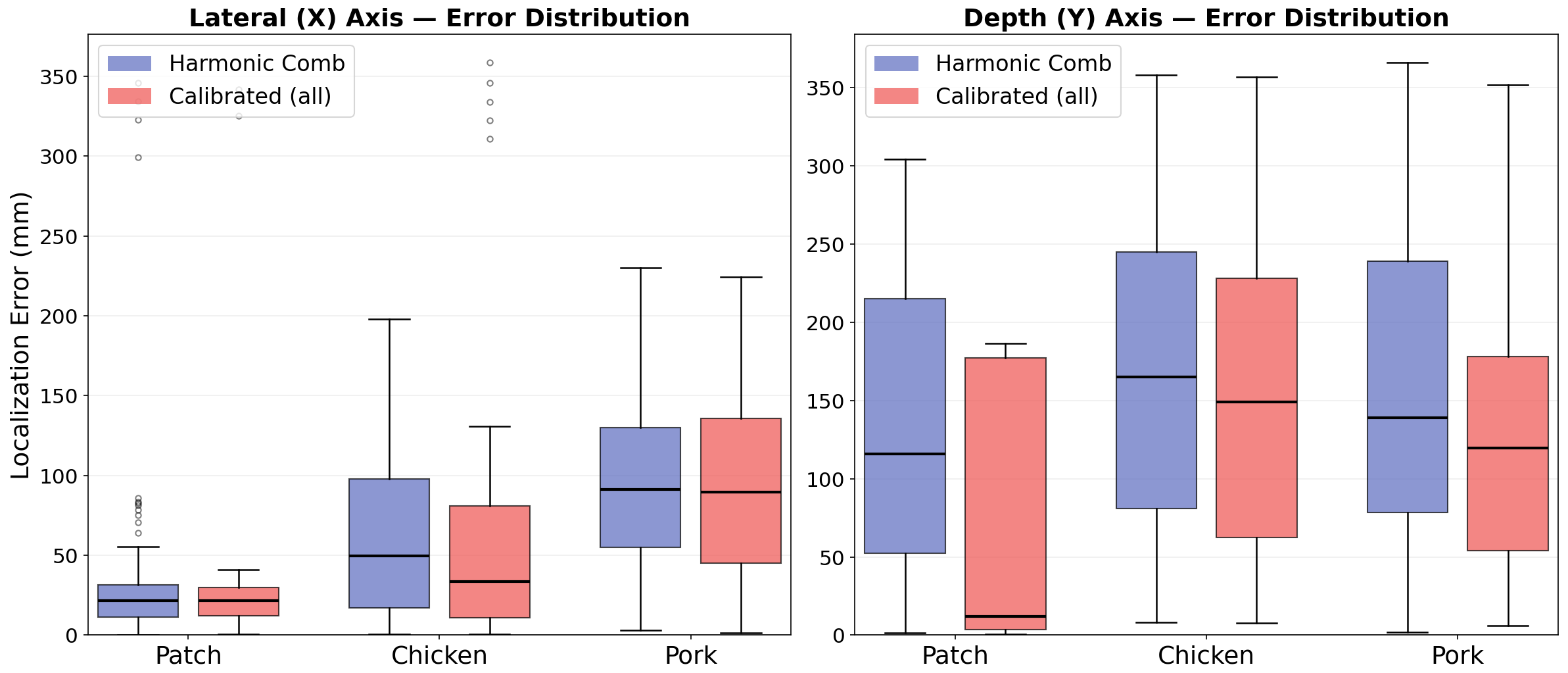}
\caption{Localization error distributions for harmonic combination and calibrated approaches across materials and spatial axes.}
\label{fig:boxplot_comparison}
\vspace{-3mm}
\end{figure*}

In the patch configuration, the residuals are 0.35 for the X-axis and 0.47 for the Y-axis, indicating strong agreement with the propagation model. In tissue conditions (chicken and pork), however, a pronounced sinusoidal residual structure emerges, particularly along the depth axis. Crucially, the spatial period of these residuals scales inversely with the operating frequency. This $1/f$ scaling is the physical signature of an unmodeled, frequency-independent path-length error, confirming that the base frequencies used for harmonic tracking are correct. Instead, the error structure is highly consistent with a two-ray multipath environment. The strong dielectric contrast at the air-tissue boundary (reflection coefficient $|\Gamma| \approx 0.76$ for muscle) introduces a secondary reflected ray that interferes with the direct path. 
To interpret this structure, consider a direct ray and a boundary-reflected ray of relative amplitude $\rho \le |\Gamma|$ that travels an additional path length $\delta(p)$, where $p$ is the target position. The measured phase deviates from the direct-path phase by
\begin{equation}
\psi(f,p) = \arg\!\left(1 + \rho\, e^{-j 2\pi f \delta(p)/c}\right), \qquad |\psi| \le \arcsin\rho,
\end{equation}
which is periodic in $\delta$ with period $\lambda = c/f$. For a locally linear path difference $\delta(p) \approx \delta_0 + g\,p$, where $g = d\delta/dp$ is set by the geometry, the error is periodic in target position with period $c/(f|g|)$, i.e., inversely proportional to frequency, as observed in Figure~\ref{fig:phase_residuals}. The residual $R = 2|\sin(\Delta\psi/2)|$, with $\Delta\psi$ the difference of two such errors, is bounded by $R \le 2\rho \le 2|\Gamma|$, approximately 1.5 for muscle ($|\Gamma| \approx 0.76$; approximately 0.8 for fat, $|\Gamma| \approx 0.40$). Residual peaks approaching 2 in tissue exceed this bound for a single reflection, indicating additional contributions, such as multiple reflections or low-SNR noise, beyond the two-ray model. The periodic structure is therefore consistent with a boundary reflection, although it does not fully explain the observed residuals. These results indicate that a major source of depth-axis phase instability is unmodeled air--tissue multipath propagation.

\subsection{Baseline Localization Performance}

We next evaluate the localization performance of the baseline algorithms. As shown in Figure~\ref{fig:boxplot_comparison}, both methods achieve comparable accuracy along the lateral axis in the patch configuration (20--23~mm). Along the depth axis, however, the seven-frequency calibrated phase-matching baseline substantially improves performance, reducing the median error from 116.0 to 14.6~mm by leveraging multi-frequency phase alignment.

\begin{figure*}[t]
    \centering
    \subfloat[Lateral (X) axis\label{fig:heatmap_x}]{%
        \includegraphics[width=0.76\linewidth]{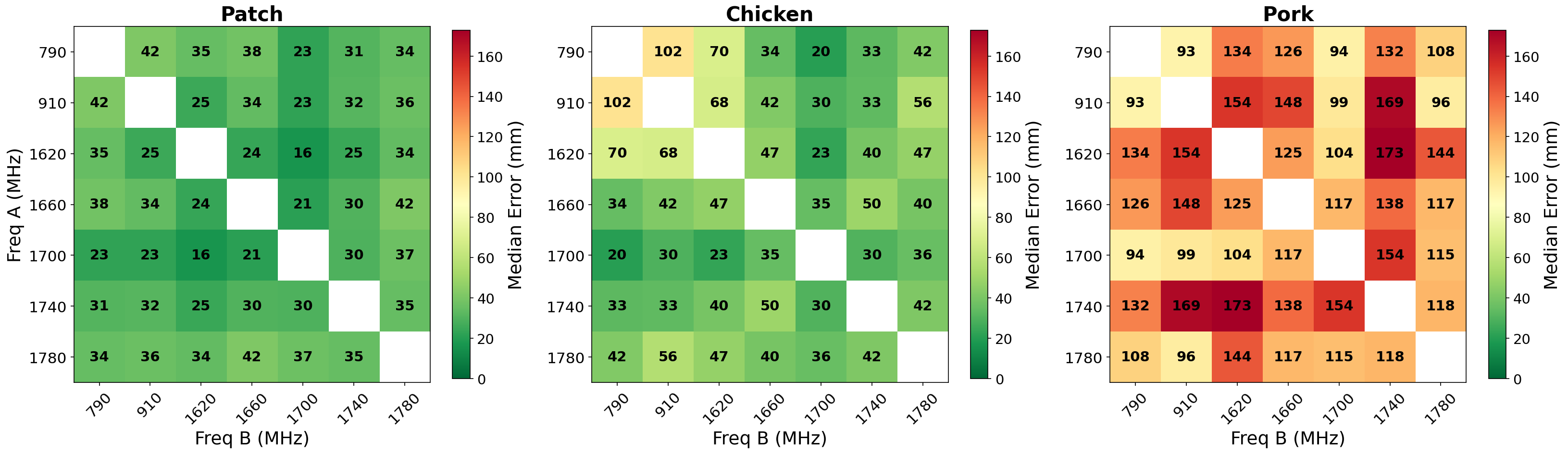}
    }\hfill
    \subfloat[Depth (Y) axis\label{fig:heatmap_y}]{%
        \includegraphics[width=0.76\linewidth]{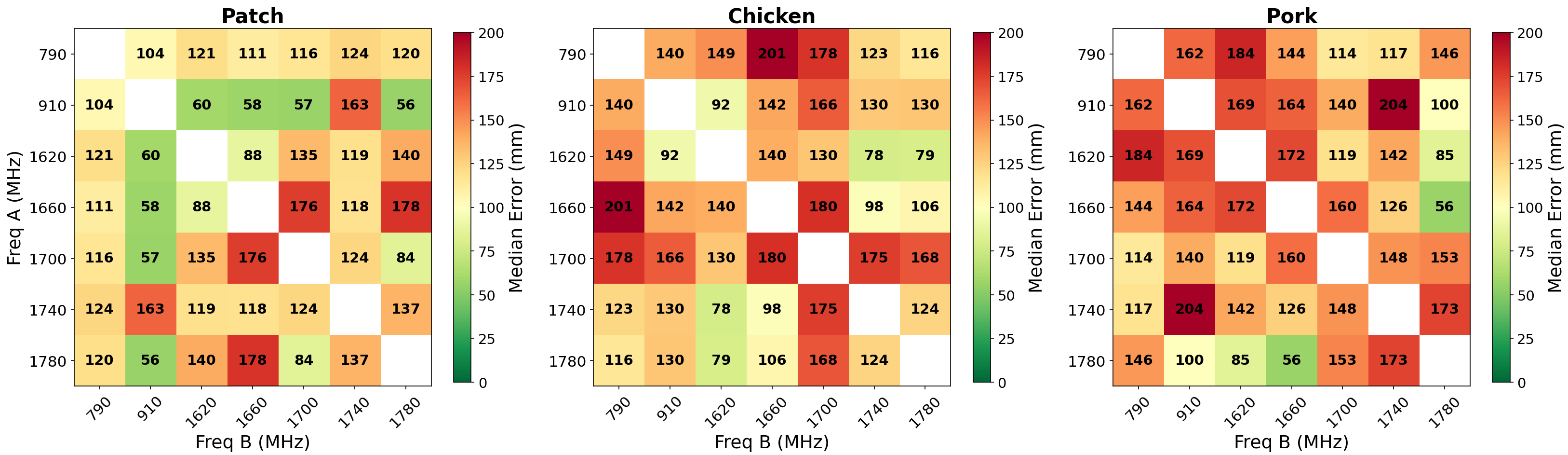}%
    }
    \vspace{-1mm}
\caption{Median localization error (mm) across all 21 possible frequency combinations for Patch, Chicken, and Pork conditions. Green colors indicate lower localization error, while red regions represent higher error. The matrices visually demonstrate that while lateral axis estimation remains relatively stable across most frequency pairs (top row), the optimal pair for depth axis estimation is highly fractured and severely sensitive to the specific tissue (bottom row).}
    \label{fig:freq_heatmaps}
    \vspace{-3mm}
\end{figure*}

In tissue scenarios, performance degrades consistently with the signal-level observations. In chicken, harmonic combination (HC) remains competitive along X (20.2~mm), while the calibrated approach degrades due to the inclusion of low-SNR frequency components. In pork, both methods exhibit large errors (90--115~mm), reflecting the severe multipath distortions previously identified. Across all configurations, depth estimation remains unstable, with wide error distributions indicating multiple local minima in the phase-based cost function caused by these boundary reflections.

\subsection{Frequency Pair Optimization and Ambiguity}
\label{sec:freq_pair_opt}

To evaluate the robustness of the baseline HC approach, we systematically tested all 21 possible frequency pairs derived from the combinations of 2 frequencies chosen from the 7 available, denoted as $C(7,2) = 21$, across the six experimental conditions, meaning three materials and two spatial axes. The objective was to determine whether the default frequency pair of 790 and 1700~MHz utilized in prior literature is universally optimal, or if dynamic frequency selection could be beneficial in mitigating tissue-specific phase ambiguities. As illustrated by the error heatmaps in Figure~\ref{fig:freq_heatmaps}, the localization performance of different frequency pairs varies substantially depending on both the propagation medium and the axis of estimation. To interpret these maps, it is helpful to contrast the lateral and depth axes. Along the lateral axis, the error landscape is relatively stable, dominated by green, lower-error regions, and the default pair performs reasonably well, largely because the strong 1700~MHz intermodulation component dominates the estimate. However, along the depth axis, the landscape becomes highly fractured with high-error regions that shift between materials, where the performance degrades severely due to mirror ambiguity and phase wrapping. Importantly, if one traces any single frequency pair across all scenarios in Figure~\ref{fig:freq_heatmaps}, their performances fluctuate significantly, visually confirming that no single pair is universally robust. Table~\ref{tab:best_freq_pairs} quantifies the impact of identifying and utilizing the optimal frequency pair for each specific condition.

\begin{table}[t]
    \centering
    \caption{Best frequency pair per condition and improvement over the default pair (790, 1700~MHz); pairs are selected post hoc using ground-truth errors (in-sample); reduction is the original median minus the best median}
    \label{tab:best_freq_pairs}
    \resizebox{\columnwidth}{!}{%
    \begin{tabular}{lcccc}
        \toprule
        Condition & Best Pair & Best Median & Original & Reduction \\
        \midrule
        Patch/X & (1620, 1700) & 16.5 mm & 22.8 mm & 6.3 mm \\
        Chicken/X & (790, 1700) & 20.2 mm & 20.2 mm & -- (Optimal) \\
        Pork/X & (790, 910) & 93.0 mm & 94.2 mm & 1.2 mm \\
        Patch/Y & (910, 1780) & 55.5 mm & 116.0 mm & 60.5 mm \\
        Chicken/Y & (1620, 1740) & 78.5 mm & 178.2 mm & 99.7 mm \\
        Pork/Y & (1660, 1780) & 56.2 mm & 114.0 mm & 57.8 mm \\
        \bottomrule
    \end{tabular}}
\vspace{-4mm}
\end{table}

\begin{figure*}[t]
\centering
\includegraphics[width=0.75\linewidth]{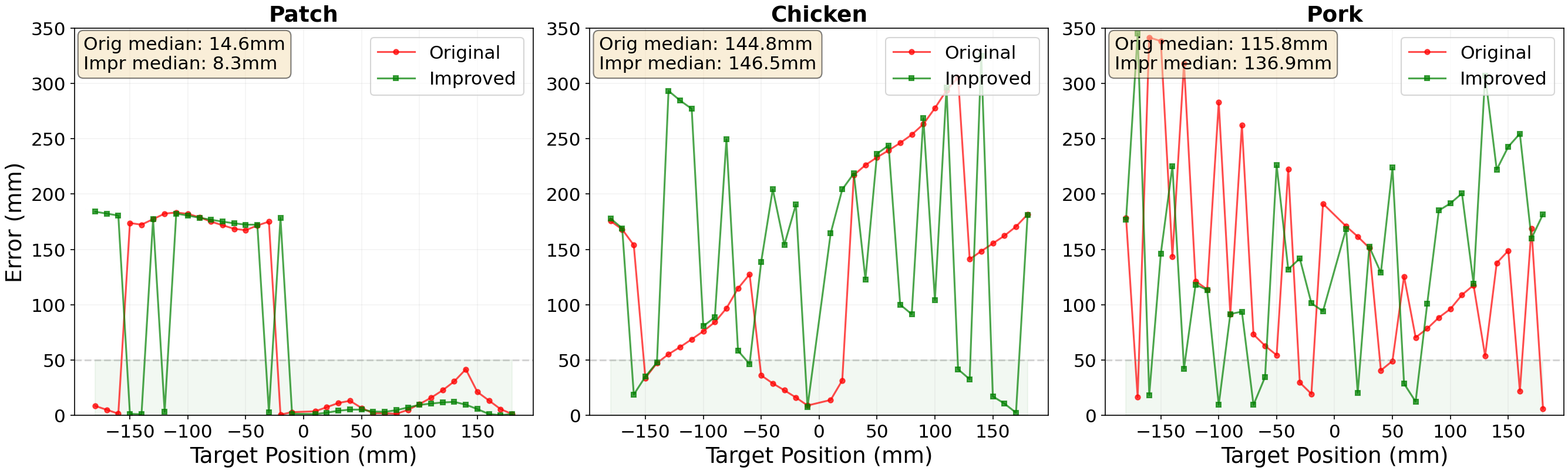}
\vspace{-1mm}
\caption{Position-by-position localization error along the depth axis, comparing the default calibrated baseline (Original) against the per-antenna voting enhancement (Improved). This spatial breakdown shows where the voting mechanism suppresses phase-wrapping outliers (e.g., in Patch) and where it becomes unstable in noise-dominated regimes (e.g., in Chicken and Pork).}
\label{fig:voting_y_axis}
\vspace{-3mm}
\end{figure*}

Based on this exhaustive search, several key conclusions emerge. First, the original ReMix default pair is highly sensitive to the environment and proves optimal in only one out of the six tested conditions, specifically for lateral localization in chicken tissue. Second, dynamically selecting the correct frequency pair yields substantial performance gains, particularly along the depth dimension, reducing the Y-axis median error by 57.8 to 99.7~mm across all tested materials (in-sample). In the Chicken/Y condition, optimizing the pair reduces the median error by 99.7~mm. Third, there is no single best frequency pair. For example, the lowest lateral error in pork is obtained with the lower-frequency pair (790, 910~MHz), whereas the best depth-axis pair is (1660, 1780~MHz) in pork and the widely spaced pair (910, 1780~MHz) in free space.

Consequently, the absence of a universally optimal frequency pair across varying biological media necessitates a more robust and adaptable aggregation strategy. This inherent physical limitation directly motivates the ensemble-based estimation approach assessed in the subsequent subsection, which leverages multiple top-performing pairs to suppress phase-wrapping outliers.

\begin{figure*}[t]
\centering
\includegraphics[width=0.79\linewidth]{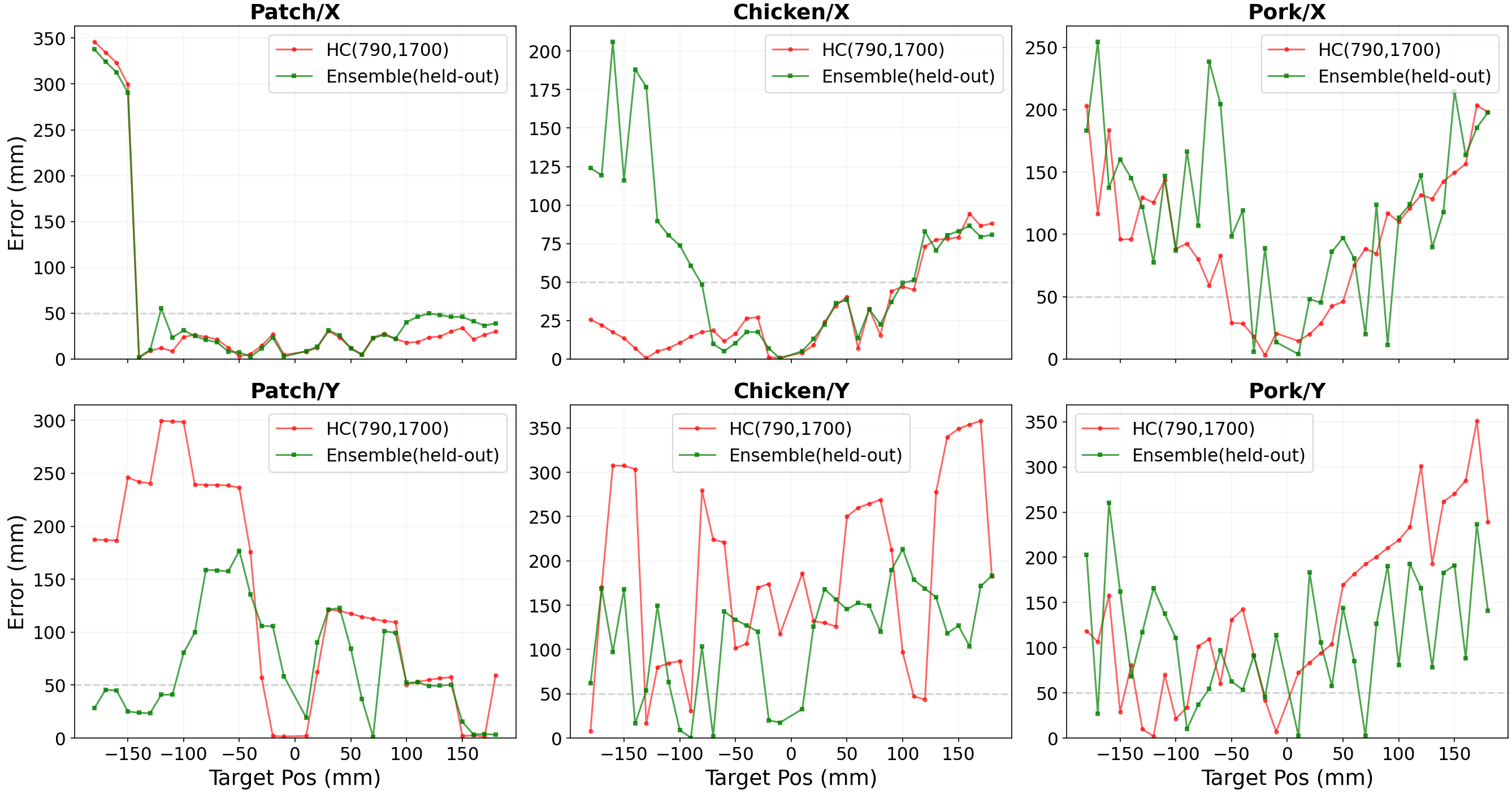}
\caption{Localization error using single-pair harmonic combination and held-out ensemble-based estimation (five best pairs, ranked on training blocks) across all conditions.}
\label{fig:ensemble_results}
\vspace{-3mm}
\end{figure*}

\vspace{-1mm}
\subsection{Impact of Algorithmic Improvements}

We evaluate per-antenna voting applied to the calibrated method.
Figure~\ref{fig:voting_y_axis} provides a position-by-position breakdown of the localization error along the depth axis. As shown in the figure, this approach improves performance when phase measurements remain coherent, most notably in Patch/Y where the median error decreases from 14.6 to 8.3~mm. However, in low-SNR conditions the method does not help, with median errors changing from 144.8 to 146.5~mm in Chicken/Y and from 115.8 to 136.9~mm in Pork/Y, as the additional consistency constraint amplifies noise-driven variability. These voting comparisons are descriptive and were not tested for statistical significance.

In contrast, the ensemble of frequency pairs, evaluated on held-out positions (Figure~\ref{fig:ensemble_results} and Table~\ref{tab:ensemble}), reduces the median depth-axis error from 116.0 to 51.2~mm in Patch/Y and from 178.2 to 126.9~mm in Chicken/Y, both significant after Holm correction, whereas in Pork/Y the improvement is small (114.0 to 108.2~mm) and not significant. Along the lateral axis, the ensemble does not improve over the baseline HC (median errors increase by 2.6, 30.0, and 24.3~mm in Patch/X, Chicken/X, and Pork/X, none significant after correction). Selecting the pairs in-sample would suggest depth-axis errors of 51.2, 75.8, and 73.8~mm in Patch, Chicken, and Pork, which overestimates the achievable gain in tissue. In sensitivity checks with 3, 5, and 6 folds, interleaved folds, and ensembles of 3 and 7 pairs, the Patch/Y and Chicken/Y improvements remain significant (threshold $0.05/6$), whereas Pork/Y is significant only with interleaved folds, in which neighboring positions inform the ranking (69.7~mm, $p=0.003$). These results indicate that aggregating well-chosen frequency pairs mitigates phase ambiguity by suppressing outliers associated with incorrect phase unwrapping and local minima selection in free space and at intermediate attenuation, but not under extreme attenuation, and that it brings no benefit along the lateral axis.

\subsection{Statistical Validation of Localization Performance}
To rigorously evaluate the algorithmic improvements, we applied a non-parametric Wilcoxon signed-rank test with a Holm step-down correction to compare paired localization errors ($n=36$ per condition) between the baseline HC and the 7-frequency Calibrated approach. The complete statistical breakdown is summarized in Table~\ref{tab:stats_analysis}.

This statistical testing reveals a crucial physical threshold. In an unobstructed, free-space multipath environment (Patch/Y), the Calibrated approach substantially reduces phase-wrapping ambiguities, significantly reducing median depth-axis error from $116.0$~mm to $14.6$~mm ($p < 0.001$). However, this advantage of the Calibrated approach vanishes when signals traverse biological tissue. For intermediate attenuation (Chicken/Y), the apparent error reduction fails to reach statistical significance after correction ($p = 0.020$, Holm threshold = $0.0125$). Under extreme attenuation (Pork/Y), where signals collapse to the $-120$~dBV processing floor, the variance largely overwhelms algorithmic phase-disambiguation, resulting in nearly identical median errors ($114.0$~mm vs $115.8$~mm, $p = 0.480$).

Furthermore, introducing additional frequencies can be detrimental if their signal-to-noise ratio is poor. On the lateral axis under intermediate tissue (Chicken/X), the baseline dual-frequency HC approach significantly outperforms the 7-frequency Calibrated approach ($20.2$~mm vs $45.2$~mm, $p < 0.001$), suggesting that aggregating severely attenuated harmonics introduces noise rather than structural information. Finally, while optimal post-hoc frequency pairing can yield large theoretical gains, these represent in-sample upper bounds for specific tissues rather than a generalized, zero-knowledge algorithmic baseline.

\begin{table}[!t]
\centering
\caption{Held-out ensemble vs.\ baseline HC (790, 1700\,MHz). Median (standard deviation) of the absolute localization error in mm. The ensemble aggregates the five best frequency pairs, ranked per condition on training blocks and evaluated on the held-out block (four contiguous position blocks, $n = 36$ paired positions). Reduction is the HC median minus the ensemble median (positive: ensemble better). In-S.: pairs ranked on all positions (oracle, for reference only). $p$-values are from a paired Wilcoxon signed-rank test; $^*$ denotes significance after Holm correction over the six conditions. Differences are computed from unrounded errors.}
\label{tab:ensemble}
\footnotesize
\begin{tabular}{@{}l c c c r l@{}}
\toprule
\textbf{Cond.} & \textbf{HC} & \textbf{Ens.} & \textbf{In-S.} & \textbf{Reduc.} & \textbf{$p$-val} \\
\midrule
Patch/X   & 22.8 (97.2)   & 25.3 (92.9)  & 21.6  & $-2.6$  & 0.169 \\
Chicken/X & 20.2 (28.1)   & 50.2 (52.0)  & 44.6  & $-30.0$ & 0.040 \\
Pork/X    & 94.2 (55.9)   & 118.6 (64.4) & 100.4 & $-24.3$ & 0.054 \\
Patch/Y   & 116.0 (96.8)  & 51.2 (49.4)  & 51.2  & 64.8    & $<0.001^*$ \\
Chicken/Y & 178.2 (103.6) & 126.9 (60.2) & 75.8  & 51.3    & $0.002^*$ \\
Pork/Y    & 114.0 (91.0)  & 108.2 (65.8) & 73.8  & 5.8     & 0.143 \\
\bottomrule
\end{tabular}%
\vspace{-3mm}
\end{table}

\begin{table}[t]
\centering
\caption{Statistical localization error analysis (HC vs. Calibrated). $p$-values are from a paired Wilcoxon signed-rank test ($n=36$). Holm thresholds are listed up to and including the first non-rejection of the step-down procedure; ``---'' marks the remaining conditions, which are not rejected. The Calibrated approach has the lower error in Patch/Y and the higher error in Chicken/X.}
\label{tab:stats_analysis}
\footnotesize
\begin{tabular}{ll|ccc|ccc}
\toprule
 & & \multicolumn{3}{c|}{\textbf{Harmonic Comb}} & \multicolumn{3}{c}{\textbf{Calibrated}} \\
\textbf{Axis} & \textbf{Tissue} & \shortstack{\textbf{Med} \\  \textbf{(mm)}} & \shortstack{\textbf{Mean} \\ \textbf{(mm)}} & \shortstack{\textbf{Std} \\  \textbf{(mm)}} & \shortstack{\textbf{Med} \\  \textbf{(mm)}} & \shortstack{\textbf{Mean} \\ \textbf{(mm)}} & \shortstack{\textbf{Std} \\  \textbf{(mm)}} \\
\midrule
\multirow{6}{*}{X} 
 & Patch & 22.8 & 52.4 & 97.2 & 21.6 & 20.0 & 11.6 \\
 & \multicolumn{7}{c}{\textit{p-value: 0.615 \quad Holm Thresh: --- \quad Significance: No}} \\
\cmidrule{2-8}
 & Chicken & 20.2 & 31.2 & 28.1 & 45.2 & 55.0 & 40.3 \\
 & \multicolumn{7}{c}{\textit{p-value: $<$0.001 \quad Holm Thresh: 0.0100 \quad Significance: Yes}} \\
\cmidrule{2-8}
 & Pork & 94.2 & 95.9 & 55.9 & 89.9 & 95.1 & 58.9 \\
 & \multicolumn{7}{c}{\textit{p-value: 0.795 \quad Holm Thresh: --- \quad Significance: No}} \\
\midrule
\multirow{6}{*}{Y} 
 & Patch & 116.0 & 134.0 & 96.8 & 14.6 & 69.8 & 79.9 \\
 & \multicolumn{7}{c}{\textit{p-value: $<$0.001 \quad Holm Thresh: 0.0083 \quad Significance: Yes}} \\
\cmidrule{2-8}
 & Chicken & 178.2 & 185.2 & 103.6 & 144.8 & 137.2 & 90.1 \\
 & \multicolumn{7}{c}{\textit{p-value: 0.020 \quad Holm Thresh: 0.0125 \quad Significance: No}} \\
\cmidrule{2-8}
 & Pork & 114.0 & 138.2 & 91.0 & 115.8 & 129.4 & 90.1 \\
 & \multicolumn{7}{c}{\textit{p-value: 0.480 \quad Holm Thresh: --- \quad Significance: No}} \\
\bottomrule
\end{tabular}
\end{table}

\vspace{-1mm}
\subsection{Validation in an Uncontrolled Environment}
\begin{figure}[t]
\centerline{\includegraphics[width=0.9\columnwidth]{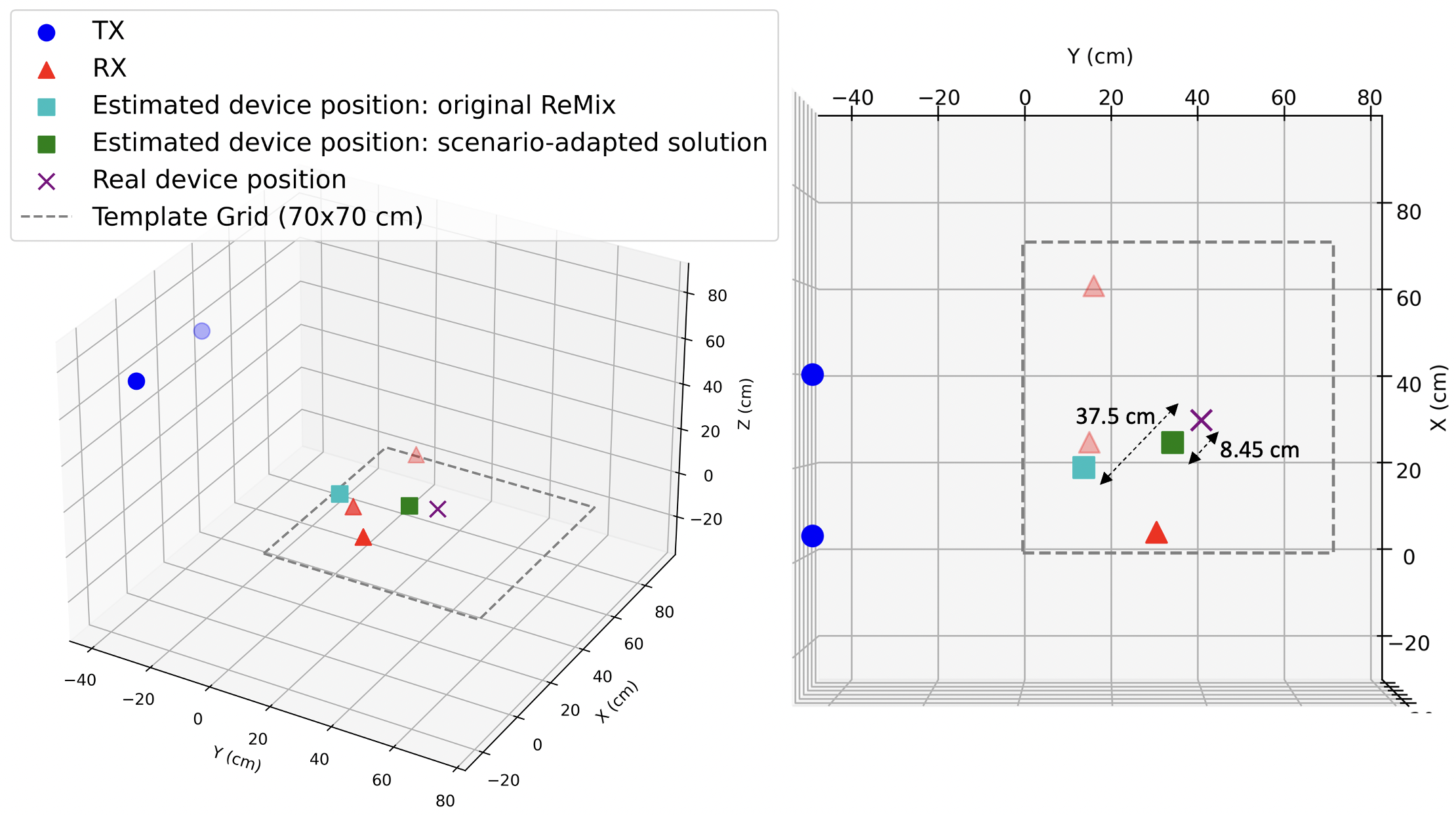}}
\vspace{-1mm}
\caption{In-pork validation with three receiving antennas: estimated and ground-truth positions of the backscatter device.}
\label{fig:localization_3rx}
\vspace{-3mm}
\end{figure}

To complement the controlled experiments conducted in the anechoic chamber, we provide a representative validation example in an uncontrolled laboratory environment. Figure~\ref{fig:localization_3rx} presents a representative in-tissue localization scenario using three receiving antennas, showing both the ground truth position and the corresponding estimated positions of the backscatter device. While the estimates generally capture the correct spatial quadrant, noticeable deviations are observed, particularly along the depth axis. Specifically, the baseline approach (the original ReMix estimator) exhibits a severe localization error of 37.5~cm. By contrast, applying the scenario-adapted solution (the same estimator configured with the material parameters and antenna geometry of this setup) reduces this error to around 8.5~cm. As this is a single example, it illustrates the behavior and is not a statistical result.
 
This behavior is consistent with the degradation observed in controlled experiments under low-SNR conditions, but is likely further amplified by environmental interference and uncontrolled multipath propagation. The larger errors likely reflect the combined impact of signal attenuation, phase instability driven by surface reflections, and measurement distortions, highlighting the challenges of deploying RF-based in-body localization systems outside controlled settings.
These results emphasize that performance observed in controlled environments represents an upper bound, and that real-world deployments introduce additional variability that must be addressed through improved system design and robustness mechanisms.
 
%% file: discussion.tex
\section{Discussion and Future Directions}

The results provide a systematic characterization of the limitations of RF-based in-body localization, showing that performance is fundamentally constrained by the combined effects of signal degradation and intrinsic phase ambiguity.

Signal quality emerges as a major limiting factor in tissue-covered scenarios. Biological materials introduce substantial attenuation, pushing the received signal close to the processing floor and directly degrading phase reliability~\cite{gabriel1996dielectric, andreuccetti1997internet, itis_database}. In highly attenuating media such as pork, the signal becomes effectively noise-dominated, while in intermediate cases (e.g., chicken), only a subset of frequencies remains usable. This reduction in effective signal diversity significantly limits the information available for localization~\cite{lodato2014numerical}. Furthermore, this signal degradation is compounded by severe unmodeled multipath reflections at dielectric boundaries. The dielectric contrast at the air-tissue interface creates strong specular reflections that systematically distort the phase, contributing to the observed depth-axis instability~\cite{dove2014analysis}.

Beyond attenuation and multipath distortions, the results highlight a more fundamental limitation, i.e., intrinsic phase ambiguity. Due to the periodic nature of phase measurements, multiple spatial configurations can produce indistinguishable observations, particularly along the depth axis. 
These structural mirror ambiguities are already present in free space with the baseline estimator (median depth-axis error of 116.0~mm in Patch/Y), are reduced by multi-frequency aggregation, and are exacerbated under low-SNR conditions such as pork. A single in-pork example (Figure~\ref{fig:localization_3rx}) is consistent with this behavior, as the baseline estimate deviates strongly along the depth axis.

This foundational study intentionally used two simple planar tissue configurations (15\,mm of chicken muscle, and 10\,mm of fat over 20\,mm of muscle for pork), with the tag embedded in the sample and a fixed tag orientation. This design isolates bulk attenuation and the dominant dielectric boundary reflections, without the confounding effects of multi-layer sub-epidermal refraction, dynamic polarization mismatch, or active blood perfusion. The experiments therefore do not recreate the layered anatomy of a living body (skin, fat, muscle, and internal organs), tissue motion, or capsule rotation, and the performance reported here should be regarded as an upper bound for realistic conditions. Further limitations are that the dielectric properties of the samples were taken from the literature and not measured, that thickness and tissue type were not varied independently (15\,mm of chicken versus 30\,mm of pork), that each condition comprises $n=36$ target positions from a single measurement campaign with one receiving horn moved to five positions, that the $-120$\,dBV level is a processing floor and not a measured receiver noise floor, so that the pork signal power is not resolved, that the ensemble requires labeled positions in the same tissue, and that the voting comparison and the uncontrolled validation are descriptive. Evaluation on multi-layer phantoms and in vivo, together with characterization of internal layer boundaries, tag orientation, polarization mismatch, capsule rotation, and dynamic near-field coupling, remains a critical next step for clinical translation.

The evaluation of algorithmic strategies further clarifies the interplay between signal quality and ambiguity resolution. Techniques such as per-antenna voting provide improvements when phase measurements are coherent, but degrade in noise-dominated low-SNR regimes. In contrast, ensemble approaches that aggregate multiple frequency pairs, evaluated on held-out positions, reduce the depth-axis median error in free space and in chicken (from 116.0 to 51.2~mm and from 178.2 to 126.9~mm, respectively, as shown in  Table~\ref{tab:ensemble}), but not in pork or along the lateral axis, showing that frequency diversity helps at low to intermediate attenuation but not under extreme attenuation. While optimizing frequency pairs post-hoc yielded substantial theoretical reductions in median error (e.g., from 178.2~mm to 78.5~mm in Chicken/Y), these represent in-sample upper bounds, of which the held-out ensemble recovers only part (126.9~mm in Chicken/Y). Achieving these bounds in practice will require dynamic, tissue-aware frequency selection mechanisms. 

Our statistical validation reveals an operational threshold: multi-frequency phase matching substantially reduces depth-axis ambiguity in free space but does not overcome extreme tissue attenuation. In highly lossy media (e.g., the 30~mm pork sample), the signal collapses to the $-120$~dBV processing floor, and the resulting physical variance overwhelms algorithmic phase-disambiguation, rendering the improvements statistically insignificant. 

These findings suggest that the bottleneck in RF in-body localization lies in signal acquisition and physical propagation realities rather than algorithmic processing~\cite{vasisht2018body}. However, while absolute millimeter-level precision is constrained by these physical limits, the demonstrated accuracy (median errors in tissue from about 2~cm laterally in chicken to about 9~cm laterally in pork and more than 10~cm in depth) may still be of interest for emerging multi-modal diagnostic capsules~\cite{cao2024robotic} that require only coarse regional context. These errors exceed the centimeter-scale accuracy typically required (Section~II), so this applies only to such coarse-context use cases. For such applications, approximate but continuous regional tracking could often be sufficient to spatially contextualize acquired biochemical and physiological data~\cite{than2012review, bianchi2019localization}, especially given the distinct spatial heterogeneity of gastrointestinal conditions and biomarkers~\cite{wang2023global, ctdna, sensorsgc}.

Translating this experimental backscatter sensing framework to real-world in-body applications is bounded by safety regulations regarding RF exposure and tissue heating. In-body continuous-wave or high-duty-cycle transmission must adhere to Specific Absorption Rate (SAR) limits to prevent thermal tissue damage~\cite{ziegelberger2020guidelines}. While our chamber experiments used fixed transmission parameters for signal recovery and multipath characterization, clinical deployments will be capped by these thermal safety thresholds. This introduces a hard trade-off, as adhering to SAR limits will cap the maximum allowable transmission power, thereby reducing the achievable signal-to-noise ratio at the receiver and exacerbating the severe tissue attenuation limits identified in our results. Future system designs could address this by integrating ultra-low-power duty cycling and highly directional external transceiver arrays.

To inform future system design, our empirical findings establish several quantitative benchmarks for in-body RF sensing. First, regarding signal quality and tissue properties, embedding the tag in 30~mm of lossy biological media (such as pork) reduces the received signal power until it collapses into the $-120$~dBV processing floor, below which our processing cannot resolve the signal. Second, for frequency selection, no single sub-2 GHz frequency pair is optimal across conditions, and the default pair ($790$, $1700$~MHz) is optimal in only one of the six tested conditions (Table~\ref{tab:best_freq_pairs}). Aggregating all frequencies is not uniformly beneficial either, because components with poor SNR can degrade the estimate (Chicken/X, Table~\ref{tab:stats_analysis}). Selecting or weighting frequencies across a wide aperture (e.g., $790$ to $1780$~MHz) is therefore preferable to a fixed pair. Finally, regarding phase ambiguity and achievable accuracy, multi-frequency phase matching reduces the median depth-axis error in the free-space reference from $116.0$~mm to $14.6$~mm, but gives no statistically significant improvement in chicken ($178.2$~mm vs.\ $144.8$~mm) or pork ($114.0$~mm vs.\ $115.8$~mm) (Table~\ref{tab:stats_analysis}). An ensemble of the five best pairs, ranked on training positions and evaluated on held-out positions, reduces the depth-axis median error to $51.2$~mm in free space and $126.9$~mm in chicken (both significant after Holm correction), but not in pork ($108.2$~mm) or along the lateral axis (Table~\ref{tab:ensemble}). It also requires labeled positions in the same tissue.

Future research could thus focus on several directions for enabling reliable and scalable in-body localization in practical clinical deployments. First, improving signal robustness through hardware design, including optimized antennas, improved matching, and more efficient backscatter mechanisms~\cite{lodato2014numerical}. Second, exploiting frequency diversity and adaptive frequency selection to mitigate attenuation and phase ambiguity effects. Third, explicitly addressing boundary reflections either through advanced multi-ray propagation modeling or practical physical mitigation strategies, such as applying index-matching materials at the body surface, or exploring hybrid frameworks combining microwave imaging and multimodal processing arrays~\cite{chandra2015microwave, geng2016hybrid}. Finally, while analytical models often struggle to capture the non-ideal realities of biological media a priori, integrating our empirical ground-truth datasets with full-wave electromagnetic simulations represents a vital future direction. This will allow for the mathematical decoupling and precise computational modeling of the complex multipath reflections observed at biological boundaries.

%% file: conclusion.tex
\section{Conclusion}

We presented a controlled experimental study of RF-based in-body sensing and localization, aimed at understanding how signal behavior in biological environments constrains system performance. Using a reproducible backscatter-based framework that spans multiple materials, frequencies, and spatial configurations, we characterized signal attenuation, phase stability, and localization accuracy under controlled ex-vivo conditions. The results show that RF-based in-body sensing is fundamentally limited by two tightly coupled physical factors: severe signal attenuation in biological tissue, and pronounced phase distortions caused by unmodeled multipath reflections at dielectric boundaries. Rather than phase coherence simply collapsing as the signal approaches the processing floor, our analysis reveals that strong specular reflections, such as those at the air-tissue interface, systematically distort the phase, creating severe structural ambiguities along the depth dimension. This suggests that the primary bottleneck for accurate localization is not purely algorithmic complexity or signal-to-noise ratio, but the physical reality of the biological propagation medium violating idealized, boundary-free tracking assumptions.

Beyond quantifying performance, this work reframes localization as a probing mechanism for understanding the sensing capabilities of RF systems in biological environments. Our findings highlight that reliable spatial inference requires not only robust estimation methods, but also a structural awareness of multi-ray propagation. While algorithmic improvements, such as calibrated multi-frequency estimation, substantially reduce structural mirror ambiguities in unobstructed environments (reaching median depth errors of 14.6~mm), and a cross-validated ensemble of frequency pairs significantly reduces depth errors in chicken surrogates, these gains were not observed in pork or along the lateral axis in our held-out analysis, suggesting that their efficacy is limited by extreme biological attenuation. In thick, highly lossy tissue (e.g., 30~mm of pork), signal degradation largely overwhelms phase-based algorithmic corrections in our measurements, indicating a practical limit for passive tracking with the evaluated estimators. Consequently, transitioning from these propagation bounds to accurate clinical tracking will require synergistic architectures that integrate physical multi-ray electromagnetic modeling, advanced signal design, dynamic polarization tracking, and machine-learning frameworks. Overall, the presented framework and analysis establish a clearer understanding of the feasibility and limitations of RF-based in-body sensing, providing a well-characterized foundation for next-generation systems. To facilitate reproducibility, the dataset, localization algorithms, and experiment reports are publicly available\footnote{\url{https://github.com/GerardCB/ReMix/tree/main}}.

%% file: ieee_pimrc_main.bbl
\begin{thebibliography}{10}

\bibitem{wang2023global}
R.~Wang, Z.~Li, S.~Liu, and D.~Zhang, ``Global, regional, and national burden
  of 10 digestive diseases in 204 countries and territories from 1990 to
  2019,'' {\em Frontiers in Public Health}, vol.~11, p.~1061453, 2023.

\bibitem{cao2024robotic}
Q.~Cao, R.~Deng, Y.~Pan, {\em et~al.}, ``Robotic wireless capsule endoscopy:
  recent advances and upcoming technologies,'' {\em Nature Communications},
  vol.~15, no.~1, p.~4597, 2024.

\bibitem{gabriel1996dielectric}
C.~Gabriel, S.~Gabriel, and E.~Corthout, ``The dielectric properties of
  biological tissues: I. literature survey,'' {\em Physics in Medicine \&
  Biology}, vol.~41, no.~11, pp.~2231--2249, 1996.

\bibitem{andreuccetti1997internet}
D.~Andreuccetti, R.~Fossi, and C.~Petrucci, ``{An Internet resource for the
  calculation of the dielectric properties of body tissues in the frequency
  range 10 Hz--100 GHz}.'' Italian National Research Council, Institute for
  Applied Physics, 1997.
\newblock Based on data by Gabriel et al. in 1996.

\bibitem{itis_database}
{IT'IS Foundation}, ``{IT'IS Database for thermal and electromagnetic
  parameters of biological tissues},'' 2023.
\newblock Online database.

\bibitem{than2012review}
T.~D. Than, G.~Alici, H.~Zhou, and W.~Li, ``A review of localization systems
  for robotic endoscopic capsules,'' {\em IEEE Transactions on Biomedical
  Engineering}, vol.~59, no.~9, pp.~2387--2399, 2012.

\bibitem{bianchi2019localization}
F.~Bianchi, A.~Masaracchia, E.~Shojaei~Barjuei, {\em et~al.}, ``Localization
  strategies for robotic endoscopic capsules: a review,'' {\em Expert Review of
  Medical Devices}, vol.~16, no.~5, pp.~381--403, 2019.

\bibitem{vasisht2018body}
D.~Vasisht, G.~Zhang, O.~Abari, H.-M. Lu, J.~Flanz, and D.~Katabi, ``In-body
  backscatter communication and localization,'' in {\em Proc. ACM SIGCOMM},
  pp.~132--146, ACM, 2018.

\bibitem{hasnain2026ai}
A.~A. Hasnain, I.~A. Shah, U.~R. Iman, N.~Abbas, and H.~Yoo, ``{AI-enhanced
  wearable antenna system for wireless capsule endoscope localization in
  heterogeneous environments},'' {\em IEEE Transactions on Antennas and
  Propagation}, 2026.

\bibitem{gao2025soft}
Q.~Gao, M.~Kim, D.~Von~Arx, E.~Zhang, X.~Zhang, H.~Ye, C.~Vogt, C.~Ehmke,
  D.~Corsino, F.~Catania, {\em et~al.}, ``Soft magnetic microrobots with remote
  sensing and communication capabilities,'' {\em Nature Communications},
  vol.~16, no.~1, p.~10489, 2025.

\bibitem{song2026ossi}
Y.~Song, H.~Li, K.~Yuan, R.~Bi, and S.~Kumar, ``Towards seeing bones at radio
  frequency,'' in {\em International Conference on Mobile Systems, Applications
  and Services}, pp.~563--579, 2026.

\bibitem{Embryology}
F.~Al~Rubian and R.~Keijzer, {\em Normal Embryology, Anatomy, and Physiology of
  the Gastrointestinal Tract}, pp.~147--153.
\newblock Cham: Springer International Publishing, 2021.

\bibitem{clinicAnatomy}
K.~L. Moore and A.~F. Dalley, {\em Clinically Oriented Anatomy}.
\newblock Wolters Kluwer India Pvt Ltd, 2018.

\bibitem{banerjee2012advances}
R.~Banerjee and D.~N. Reddy, ``Advances in endoscopic imaging: Advantages and
  limitations,'' {\em Journal of Digestive Endoscopy}, vol.~3, no.~S 05,
  pp.~007--012, 2012.

\bibitem{Baumgart}
D.~C. Baumgart and W.~J. Sandborn, ``Crohn's disease,'' {\em The Lancet},
  vol.~380, no.~9853, pp.~1590--1605, 2012.

\bibitem{ungaro2019treat}
R.~Ungaro, J.-F. Colombel, T.~Lissoos, and L.~Peyrin-Biroulet, ``A
  treat-to-target update in ulcerative colitis: a systematic review,'' {\em The
  American journal of gastroenterology}, vol.~114, no.~6, p.~874, 2019.

\bibitem{cancerStats}
F.~Bray, M.~Laversanne, H.~Sung, J.~Ferlay, R.~L. Siegel, I.~Soerjomataram, and
  A.~Jemal, ``{Global cancer statistics 2022: GLOBOCAN estimates of incidence
  and mortality worldwide for 36 cancers in 185 countries},'' {\em CA: a cancer
  journal for clinicians}, vol.~74, no.~3, pp.~229--263, 2024.

\bibitem{reviewCRC}
J.~J. Granados-Romero, A.~I. Valderrama-Trevi{\~n}o, E.~H. Contreras-Flores,
  B.~Barrera-Mera, M.~Herrera~Enr{\'\i}quez, K.~Uriarte-Ru{\'\i}z, J.~C.
  Ceballos-Villalba, A.~G. Estrada-Mata, C.~Alvarado~Rodr{\'\i}guez, and
  G.~Arauz-Pe{\~n}a, ``Colorectal cancer: a review,'' {\em International
  Journal of Research in Medical Sciences}, vol.~5, pp.~4667--4676, November
  2017.

\bibitem{ctdna}
J.-H. Li, D.-Y. Zhang, J.-M. Zhu, and L.~Dong, ``{Clinical applications and
  perspectives of circulating tumor DNA in gastric cancer},'' {\em Cancer Cell
  International}, vol.~24, no.~1, p.~13, 2024.

\bibitem{mirna1}
J.~Lv, H.-P. Zhao, K.~Dai, Y.~Cheng, J.~Zhang, and L.~Guo, ``{Circulating
  exosomal miRNAs as potential biomarkers for Barrett's esophagus and
  esophageal adenocarcinoma},'' {\em World Journal of Gastroenterology},
  vol.~26, no.~22, p.~2889, 2020.

\bibitem{cea11}
X.~Gu, Z.~She, T.~Ma, S.~Tian, and H.-B. Kraatz, ``Electrochemical detection of
  carcinoembryonic antigen,'' {\em Biosensors and Bioelectronics}, vol.~102,
  pp.~610--616, 2018.

\bibitem{sept91}
L.~Song, J.~Jia, X.~Peng, W.~Xiao, and Y.~Li, ``The performance of the sept9
  gene methylation assay and a comparison with other crc screening tests: a
  meta-analysis,'' {\em Scientific Reports}, vol.~7, no.~1, p.~3032, 2017.

\bibitem{biomarkersCRC}
N.~Vatandoost, J.~Ghanbari, M.~Mojaver, A.~Avan, M.~Ghayour-Mobarhan,
  R.~Nedaeinia, and R.~Salehi, ``Early detection of colorectal cancer: from
  conventional methods to novel biomarkers,'' {\em Cancer Research and Clinical
  Oncology}, vol.~142, no.~2, pp.~341--351, 2016.

\bibitem{sensorsgc}
A.~E. Avanu, A.~M. Ciubotariu, and G.~Dodi, ``Can nano yield big insights?
  oligonucleotide-based biosensors in early diagnosis of gastric cancer,'' {\em
  Chemosensors}, vol.~12, no.~3, p.~44, 2024.

\bibitem{biosensorcrc}
G.~Casula, S.~Lai, E.~Loi, {\em et~al.}, ``An innovative pcr-free approach for
  dna methylation measure: An application for early colorectal cancer detection
  by means of an organic biosensor,'' {\em Sensors and Actuators B: Chemical},
  vol.~398, p.~134698, 2024.

\bibitem{lodato2014numerical}
R.~Lodato, V.~Lopresto, R.~Pinto, and G.~Marrocco, ``{Numerical and
  experimental characterization of through-the-body UHF-RFID links for passive
  tags implanted into human limbs},'' {\em IEEE Transactions on Antennas and
  Propagation}, vol.~62, no.~10, pp.~5298--5306, 2014.

\bibitem{MRIandCT}
U.~I. Attenberger, J.~Morelli, J.~Budjan, T.~Henzler, S.~Sourbron, M.~Bock,
  P.~Riffel, D.~Hernando, M.~M. Ong, and S.~O. Schoenberg, ``Fifty years of
  technological innovation: Potential and limitations of current technologies
  in abdominal magnetic resonance imaging and computed tomography,'' {\em
  Investigative Radiology}, vol.~50, pp.~584--593, September 2015.

\bibitem{dove2014analysis}
I.~Dove, ``Analysis of radio propagation inside the human body for in-body
  localization purposes,'' Master's thesis, University of Twente, 2014.

\bibitem{chang2025dailybeat}
Z.~Chang, P.~Wang, X.~Ma, F.~Zhang, D.~Zhang, L.~Chen, B.~Jouaber, and
  D.~Zhang, ``{DailyBeat: reliable cardiac sensing under self-induced dynamic
  interference using mmWave radar},'' {\em Proceedings of the ACM on
  Interactive, Mobile, Wearable and Ubiquitous Technologies}, vol.~10, no.~3,
  pp.~1--35, 2026.

\bibitem{chandra2015microwave}
R.~Chandra, A.~J. Johansson, M.~Gustafsson, and F.~Tufvesson, ``A microwave
  imaging-based technique to localize an in-body rf source for biomedical
  applications,'' {\em IEEE Transactions on Biomedical Engineering}, vol.~62,
  no.~5, pp.~1231--1241, 2015.

\bibitem{geng2015hybrid}
Y.~Geng and K.~Pahlavan, ``On the accuracy of rf and image processing based
  hybrid localization for wireless capsule endoscopy,'' in {\em IEEE Wireless
  Communications and Networking Conf.}, pp.~452--457, 2015.

\bibitem{geng2016hybrid}
Y.~Geng and K.~Pahlavan, ``Design, implementation, and fundamental limits of
  image and rf based wireless capsule endoscopy hybrid localization,'' {\em
  IEEE Transactions on Mobile Computing}, vol.~15, no.~8, pp.~1951--1964, 2016.

\bibitem{khan2019review}
U.~Khan, S.~N. Makarov, Y.~Ye, R.~Fu, P.~Swar, and K.~Pahlavan, ``Review of
  computational techniques for performance evaluation of rf localization inside
  the human body,'' {\em IEEE Reviews in Biomedical Engineering}, vol.~12,
  pp.~123--137, 2019.

\bibitem{ye2014crlb}
Y.~Ye, K.~Pahlavan, G.~Bao, P.~Swar, and K.~Ghaboosi, ``Comparative performance
  evaluation of rf localization for wireless capsule endoscopy applications,''
  {\em International Journal of Wireless Information Networks}, vol.~21, no.~3,
  pp.~208--222, 2014.

\bibitem{pahlavan2012rf}
K.~Pahlavan, G.~Bao, Y.~Ye, S.~Makarov, U.~Khan, P.~Swar, D.~Cave, A.~Karellas,
  P.~Krishnamurthy, and K.~Sayrafian, ``{RF} localization for wireless video
  capsule endoscopy,'' {\em International Journal of Wireless Information
  Networks}, vol.~19, pp.~326--340, Dec. 2012.

\bibitem{pourhomayoun2014sparsity}
M.~Pourhomayoun, Z.~Jin, and M.~L. Fowler, ``Accurate localization of in-body
  medical implants based on spatial sparsity,'' {\em IEEE Transactions on
  Biomedical Engineering}, vol.~61, no.~2, pp.~590--597, 2014.

\bibitem{vives2025pimrc}
N.~Vives~Zaguirre, O.~Lasierra, F.~Lemic, G.~Calvo, P.~Galv{\'a}n~Calder{\'o}n,
  G.~Garcia, S.~Abadal, and X.~Costa-P{\'e}rez, ``Experimental assessment of a
  framework for in-body rf-backscattering localization,'' in {\em IEEE
  Personal, Indoor and Mobile Radio Communications}, 2025.

\bibitem{ziegelberger2020guidelines}
G.~Ziegelberger, R.~Croft, M.~Feychting, A.~C. Green, A.~Hirata, G.~d'Inzeo,
  K.~Jokela, S.~Loughran, C.~Marino, S.~Miller, {\em et~al.}, ``{Guidelines for
  limiting exposure to electromagnetic fields (100 kHz to 300 GHz)},'' {\em
  Health physics}, vol.~118, no.~5, pp.~483--524, 2020.

\end{thebibliography}
